\pdfoutput=1

\documentclass[letterpaper,twocolumn,10pt]{article}
\usepackage{usenix}
\usepackage{amsmath}
\usepackage{amssymb}
\usepackage{booktabs}
\usepackage{array}
\usepackage{graphicx}
\usepackage{placeins}
\usepackage{float}
\hypersetup{hypertexnames=false}
\hypersetup{
  pdftitle={What Did You Retrieve? Recovering Query Routing from Shared RAG Vector Indices},
  pdfauthor={Hongming Fei, Zeming Fei, Siddhant Dash, Ankit Garg, Xiaoyang Wang, Ying Zhang, Biplab Sikdar}
}
\graphicspath{{figures/}}

\newcommand{\ArrivalFpPerSec}{0.44}

\begin{document}

\date{}

\title{\Large \bf What Did You Retrieve?\\
       Recovering Query Routing from Shared RAG Vector Indices}
\author{
{\rm Hongming Fei$^{1}$\quad Zeming Fei$^{2}$\quad Siddhant Dash$^{3}$\quad Ankit Garg$^{3}$}\\
{\rm Xiaoyang Wang$^{4}$\quad Ying Zhang$^{2}$\quad Biplab Sikdar$^{1}$}\\[4pt]
{\normalsize $^{1}$National University of Singapore\qquad $^{2}$University of Technology Sydney}\\
{\normalsize $^{3}$Cisco Systems\qquad $^{4}$University of New South Wales}\\[4pt]
{\small\ttfamily fei.hongming@u.nus.edu, feizeming@outlook.com, dashs@cisco.com, agarg3@cisco.com,}\\
{\small\ttfamily xiaoyang.wang1@unsw.edu.au, Ying.Zhang@uts.edu.au, bsikdar@nus.edu.sg}
}

\maketitle

\begin{abstract}
Production retrieval-augmented generation (RAG) systems may share read-only vector indices across co-located workers to reduce memory duplication. We show that this sharing exposes query-dependent approximate nearest neighbor (ANN) routing through shared physical pages. A co-resident process with read access to the same index can use Flush+Reload to recover retrieval identity without observing the query, embedding, retrieved text, or generated response.

We uncover a granularity hierarchy with a consistent spatial-temporal asymmetry. \textbf{Set narrowing} recovers the spatial footprint, identifying the active partition or unordered IVF probe set, and is the more robust channel: on unmodified Qdrant and Milvus deployments, it recovers routed partitions or shards at 0.98 to 1.00 top-1 accuracy, and on an enterprise corpus it recovers query department at 0.97 from a single retrieval. In contrast, \textbf{order pinning} uses first-touch timing to identify the winning IVF cell, reaching 0.33 top-1 from a single traversal, but degrades under co-resident concurrency and serving parallelism. Without a synchronized query window, spatial region decoding remains possible, while designated-victim attribution closely tracks traffic share.

The same asymmetry governs defense cost. Randomizing IVF scan order suppresses the temporal order signal at 2.5\% latency overhead while preserving the returned top-$k$. Hiding spatial routing instead requires query-independent coverage, incurring 14$\times$ to 69$\times$ end-to-end latency in our measurements. Shared ANN indices therefore create an access-pattern privacy boundary that must be considered alongside the memory savings of physical index sharing.
\end{abstract}

\section{Introduction}

Retrieval-Augmented Generation (RAG)~\cite{lewis2020rag} is widely used to deploy large language
models (LLMs) over private or proprietary knowledge. A user query is embedded, an
\emph{approximate nearest neighbor} (ANN) index retrieves the most relevant documents, and the
retrieved text is supplied to the LLM as context. The ANN index is typically an inverted-file
(IVF) or graph-based (HNSW) structure served by systems such as Faiss~\cite{douze2024faiss} and
Milvus~\cite{wang2021milvus}. At production scale, these indices can be expensive to duplicate in
memory, so multiple retrieval workers over the same knowledge base commonly share a read-only
mapping of one on-disk index (Section~\ref{sec:prelim}). This optimization creates an unusual
security boundary: mutually distrusted processes can share the same physical index pages even when
the query, its embedding, the retrieved text, and the generated response remain private to the
retrieval worker.

\emph{Retrieval is fast because it routes.} Rather than scan the entire corpus, a retrieval system
uses query-dependent decisions to prune most of the search space. A metadata partition key may
restrict a filtered query to one physical segment; an IVF coarse quantizer selects only
$n_{\text{probe}}$ of $n_{\text{list}}$ inverted lists; and an HNSW traversal descends into a
query-dependent neighborhood of the graph. These decisions occur at different layers of the
retrieval stack, but they share one property: they are functions of the query and are realized as
memory accesses to the underlying index. When that index is physically shared, the optimization
that makes retrieval efficient therefore creates a query-dependent footprint on pages that a
co-resident process may also map.

That footprint matters because \emph{where retrieval goes can itself be sensitive}. Enterprise
knowledge bases are often organized around customers, projects, vulnerabilities, legal matters, or
medical topics. Learning which part of such a corpus a query reaches can reveal user intent even if
none of the query contents or retrieved text is exposed. In a law firm's RAG deployment, for
example, learning that a query was routed to the \emph{Acme Corp.} matter can reveal that Acme is
under active work; in a clinical assistant, learning that retrieval entered a disease-specific
region can reveal the condition being investigated. We refer to such information, e.g., the partition,
semantic region, ANN cell, or document reached by retrieval, as \emph{retrieval identity}.

Prior work has shown that query-dependent behavior in the LLM \emph{generation} pipeline can leak
prompt attributes through shared caches, expert routing, and encrypted traffic patterns
(Section~\ref{sec:related}). RAG privacy work, meanwhile, has focused largely on the content exposed
through embeddings, retrieved passages, or generated outputs~\cite{sokrag2026}. Oblivious ANN
constructions already treat access-pattern privacy as necessary
~\cite{pacmann2024,stefanov2013pathoram}, but it has remained unclear what a real ANN traversal
actually reveals in a deployed system. In particular, three practical questions remain unanswered:
can a co-resident process recover the routing footprint of an unmodified ANN search; what
retrieval identity does that footprint reveal, from coarse partitions to individual results; and
which parts of the leakage survive realistic serving conditions, at what cost to hide?

We answer these questions by measuring retrieval routing as a side channel on real hardware and
served vector stores. Our central finding is a \emph{granularity hierarchy}: the coarser the routing
decision, the more robust its leakage, while finer-grained leakage increasingly depends on temporal
correspondence in the traversal. At the coarsest level, metadata routing selects a physical
partition or shard, directly exposing the routed object when its pages are distinguishable. Below
that, the unordered set of IVF cells probed by a coarse quantizer identifies a semantic region of
the corpus. Finer still, the order in which those cells are first touched carries information about
the winning ANN cell; when cells contain only a few documents, traversal order can further narrow
the retrieved result. This ordering is counterintuitive but consistent throughout our evaluation:
\emph{coarse spatial routing is the easiest signal to recover and the most expensive to hide,
whereas fine temporal routing carries more precise identity but is substantially more fragile}
(Table~\ref{tab:grans}).

\begin{figure*}[t]
    \centering
    \includegraphics[width=0.98\textwidth]{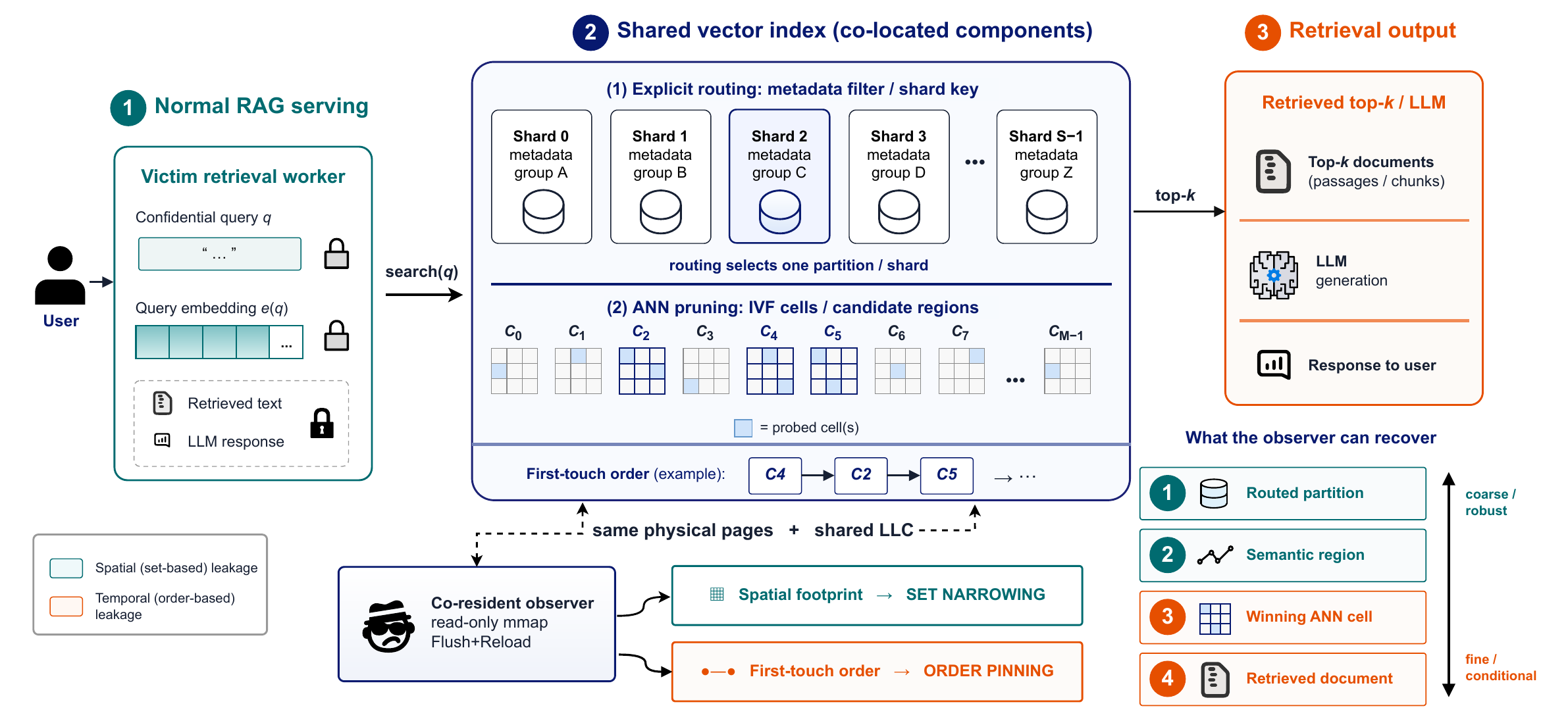}
    \caption{System overview. A co-resident observer sharing the vector index recovers
    query-dependent retrieval routing from the spatial footprint and first-touch order of the
    index traversal.}
    \label{fig:threat}
\end{figure*}

The distinction is visible directly in the memory trace. A co-resident process with a read-only
mapping of the shared index uses Flush+Reload~\cite{yarom2014flushreload} to observe accesses to the
index structures (Fig.~\ref{fig:threat}). We separate the leakage into two mechanisms.
First, \textbf{set narrowing} reads the \emph{spatial footprint}: by monitoring the shared
inverted-list code arrays, the attacker learns which IVF cells were probed and narrows the
retrieved region to that candidate set. This signal does not require reconstructing the traversal
timeline; a touched line can remain observable after the retrieval completes, which makes the set
channel comparatively robust to scheduling noise and concurrent activity. Second,
\textbf{order pinning} reads the \emph{temporal footprint}: IVF scans its selected cells in
increasing centroid distance, and in our builds the nearest probed cell contains the winning result
for roughly $0.6$ of queries. A timed Flush+Reload probe that recovers the order of first touches
can therefore pin the winning cell substantially better than an unordered set alone. The price is
a much stronger timing requirement: concurrent accesses, serving parallelism, batching, core
migration, compressed layouts, and probe timing all degrade this correspondence
(Section~\ref{sec:eval:l3bounds}).

This hierarchy also determines the defense trade-off. Destroying first-touch order is cheap:
randomizing the IVF scan order removes the temporal signal at $2.5\%$ latency overhead while
preserving the returned top-$k$. In contrast, removing the spatial signal poses a fundamentally different challenge. As long as mutually distrusted components share the same physical index pages, hiding which region was routed
requires making the accessed region query-independent (in the limit, scanning all candidate
regions), which costs $14\times$ to $69\times$ in our measurements. Alternatively, the system must remove
the sharing prerequisite itself by separating index pages or cache domains across trust boundaries.

We make three contributions:

\begin{itemize}

\item \textbf{Routing leakage spans multiple granularities.}
We characterize retrieval access-pattern leakage from coarse metadata routing to fine-grained ANN
traversal, using a co-resident Flush+Reload monitor against native Faiss and against unmodified
Milvus and Qdrant deployments.

\item \textbf{The leakage reveals semantic retrieval identity.}
We calibrate recovered access patterns against label taxonomies defined outside the embedding
pipeline, obtaining metadata partitions, semantic regions, and multi-hop retrieval trajectories. We
then remove the synchronized query window and measure what attribution to a designated victim costs
without it.

\item \textbf{Leakage robustness dictates the cost of defense.}
We evaluate which signals persist across vector stores, index families, microarchitectures, and
serving conditions, and we implement the corresponding defenses and measure what each one costs.

\end{itemize}

\subsection{Related Work}
\label{sec:related}

\noindent\textbf{Side channels in LLM serving.}
Early Bird~\cite{earlybird2024} and prompt-cache audits~\cite{auditprompt2025} exploit shared
prefix or semantic KV caches to infer other users' prompts. MoEcho~\cite{moecho2025} recovers input
attributes from mixture-of-experts routing decisions, while Gao et al.~\cite{gao2025iknow} extract
tokens from a local LLM through token embedding cache accesses. SpliceLeak~\cite{spliceleak2026}
is the closest RAG-specific precedent. It attacks the non-prefix KV cache formed after retrieved
chunks are spliced into a prompt and infers chunk residency from subsequent cache reuse. Our
channel appears earlier in the pipeline, observing routing decisions from a memory mapping of the
retrieval index before retrieved text reaches the LLM, and therefore remains applicable when
generation is remote or when KV caches are isolated per tenant.

At the network layer, Whisper Leak~\cite{whisperleak2025} infers conversation topics from packet
sizes and timing. Such exterior signals reveal retrieval metadata only when response size or timing correlates with
the target label, which Section~\ref{sec:eval:baseline} quantifies against index-side leakage at
every granularity.

\noindent\textbf{Access-pattern leakage.}
The observation that search access patterns can compromise query confidentiality underlies the
leakage-abuse literature on encrypted search. Prior attacks show that observed identifiers can
enable query recovery~\cite{islam2012access,cash2015leakage}, while volume and range leakage can
enable database reconstruction~\cite{kellaris2016generic}. These studies consider encrypted
databases whose interfaces expose logical access patterns, primarily for exact-match or range
queries. Our setting differs at two levels. First, the index is not encrypted, so the physical
access pattern must itself be recovered from microarchitectural state. Second, the query predicate
is approximate nearest-neighbor search, whose pruning mechanisms expose a distinct hierarchy of
routing information. At the metadata partition layer, the monitored object is the memory-mapped
segment selected during routing, which is the segment-level analogue of page-cache
attacks~\cite{gruss2019pagecache}. Across all evaluated granularities, our channel targets
retrieval identity rather than document contents, making it distinct from embedding
inversion~\cite{morris2023invert}.

\noindent\textbf{Cache side channels and private retrieval.}
Flush+Reload~\cite{yarom2014flushreload} and Prime+Probe~\cite{liu2015llc} are foundational
last-level cache side-channel primitives, with Prime+Probe additionally requiring eviction-set
construction~\cite{vila2019eviction}. Shared-memory cache attacks become possible when processes
map the same physical pages, including through page deduplication or shared read-only
mappings~\cite{bosman2016dedup}. Cache Telepathy~\cite{yan2020telepathy} provides the closest
structural analogy by recovering DNN architectures from victim accesses to a shared GEMM library.
There, the shared object is code and its access pattern identifies the model. Here, the shared
object is the ANN index and its access pattern reveals properties of the query.

Existing oblivious ANN designs based on Path ORAM~\cite{pacmann2024,stefanov2013pathoram}
treat ANN traversal patterns as sensitive and hide them cryptographically at substantial cost.
We supply the measurement that assumption lacks, on deployed ANN systems. Other defenses protect
adjacent components: SecEmb~\cite{secemb2025} protects embedding lookups,
KV-Cloak~\cite{kvcloak2026} protects KV caches, and Obelix~\cite{obelix2025} provides a generic
ORAM abstraction. None characterizes or suppresses the query-dependent traversal footprint of the
shared ANN index studied here.

\section{Background and Threat Model}
\label{sec:prelim}

Figure~\ref{fig:threat} summarizes our operational setting. The side channel relies on three conditions: retrieval makes query-dependent routing decisions, mutually distrusted processes share the physical pages backing the index, and a co-resident observer can infer accesses to those pages through shared system state. We first describe the IVF routing properties that create the signal, then explain how shared index pages make these accesses observable, and finally define the deployment and adversary assumptions used throughout the paper.

\subsection{Query-Dependent Routing in IVF}

A standard RAG knowledge base indexes $N$ document embeddings in $\mathbb{R}^d$ for fast similarity search. An inverted file (IVF) index partitions the embedding space into $n_{\text{list}}$ Voronoi cells via $k$-means clustering. Each cell $c$ stores the document codes, either raw or quantized, in a contiguous \emph{inverted list} $L_c$. During query execution, the query embedding $q$ is compared against all cell centroids. The retrieval engine then selects the $n_{\text{probe}}$ nearest centroids and scans their inverted lists in increasing centroid distance to score candidate documents and return the top results.

Three properties of this traversal govern the information exposed by its physical access pattern:
\begin{itemize}
    \item \emph{Sparsity:} Only a small subset, $n_{\text{probe}} \ll n_{\text{list}}$, of inverted lists is scanned, and their identities depend on $q$.
    \item \emph{Coverage:} The returned top-1 document must reside in one of the scanned candidate lists.
    \item \emph{Ordering:} Selected lists are processed in increasing centroid distance, so lists closer to the query are accessed earlier and the returned top-1 document tends to reside in one of these early cells.
\end{itemize}
Sparsity and coverage make the unordered probe set informative, whereas scan ordering introduces an additional temporal signal that can further distinguish cells within that set.

We define the \emph{retrieved cell} $Y$ as the IVF cell containing the returned top-1 result. Recovering $Y$ therefore localizes the returned document to one of the $n_{\text{list}}$ IVF cells. Section~\ref{sec:eval:semantic} evaluates when these geometric cells also correspond to meaningful semantic regions of the corpus. We focus on IVF because its probe-set and scan-order structure makes the spatial and temporal components explicit. Section~\ref{sec:eval:general} later evaluates analogous access-pattern leakage in graph-based ANN search.

\subsection{Observability through a Shared Index}

The fundamental prerequisite for the channel is that the adversary and victim map the same physical index pages. When multiple local processes memory-map the same read-only file, the operating system can back their virtual mappings with the same file-cache pages, without requiring memory deduplication. Kernel Samepage Merging (KSM) provides an alternative path to page sharing, but it is unnecessary in our threat model~\cite{bosman2016dedup}. Our validation confirms this prerequisite: mappings of the same inode produce a measurable signal, whereas byte-identical private copies produce no detectable hits in our experiment.

The shared mapping exposes two distinct forms of observable state, which we keep separate throughout the paper.

\emph{Cache-line presence} captures recent fine-grained accesses to the shared index structure. A co-resident adversary uses Flush+Reload~\cite{yarom2014flushreload}: it flushes a targeted cache line in its own mapping with \texttt{clflush}, allows the victim to execute, and then times a reload. A low reload latency indicates that the victim accessed the same physical cache line. In IVF indices, monitoring the initial cache line of each nonempty inverted list provides a direct signal of which lists were accessed. Lines touched during retrieval can remain resident in the cache hierarchy after the search completes until subsequent activity evicts them, allowing the attacker to recover the spatial probe set without reconstructing the complete traversal timeline.

\emph{Page residency} records whether file-backed index pages are currently resident in the operating-system page cache. When the adversary can open the corresponding files, operating-system interfaces such as \texttt{mincore} and \texttt{preadv2(RWF\_NOWAIT)} expose this coarser state without LLC timing. Page residency is sufficient to reveal metadata routing when distinct partitions or shards occupy distinguishable files or segments, as evaluated in Section~\ref{sec:eval:partition}.

Cache-line observation also depends on processor cache topology. On AMD Zen architectures, the LLC is shared within a Core Complex (CCX), so adversary and victim must execute within the same LLC domain. On processors with a socket-wide shared LLC, this placement constraint is correspondingly weaker. We evaluate the placement requirement directly in Appendix~\ref{app:sharing}.

\subsection{Threat Model}

\noindent\textbf{Deployment and protected asset.}
We consider mutually distrusted software components within a single administrative tenant that legitimately share a read-only knowledge-base index, such as retrieval workers, serving replicas, and auxiliary jobs. Figure~\ref{fig:threat} illustrates this trust boundary. These components share index pages for efficiency but need not be trusted with one another's query activity. Faiss supports memory-mapped on-disk IVF indexes~\cite{faiss_ondisk}, and Kubernetes defines the \texttt{ReadOnlyMany} access mode for mounting a volume read-only by many nodes~\cite{k8s_storage}. We do not assume that unrelated cloud customers share an index.

The protected asset is \emph{retrieval identity}, meaning which portion of the shared index a victim query reaches. Under explicit metadata routing, this may correspond to a partition, shard, or filter value. Under ANN pruning, it may correspond to an emergent semantic region, an exact ANN cell, or a small candidate set of documents. The adversary does not observe the raw query, query embedding, retrieved text, or generated response.

\noindent\textbf{Adversary capabilities.}
The adversary is an unprivileged or compromised component within the same administrative tenant but outside the retrieval worker's trust domain, such as a compromised sidecar or a co-scheduled auxiliary job. It can execute native code on the same host and has read access to the index pages through a shared volume or memory-mapped file.

Following Kerckhoffs's principle, the adversary may know the index format and retrieval algorithm, derive offsets of relevant index structures from its own mapping, and issue its own calibration queries. During victim execution, it measures only its own mapping to infer which lists, segments, or graph structures the victim accessed. It does not inspect or modify the victim's address space and does not observe the query, embedding, retrieved text, generated response, network traffic, or service logs.

The attack does not require a shared PID namespace, \texttt{CAP\_SYS\_PTRACE}, kernel tracing, or any equivalent mechanism for inspecting the retrieval process. Such capabilities would provide a substantially stronger observation path and make the side channel unnecessary. File-read permissions remain deployment specific, as described below. The victim may execute in a separate process or container. Cross-VM scenarios are in scope only when the same physical index pages are explicitly shared across VMs.

\noindent\textbf{Access permissions in evaluated systems.}
The required file permissions depend on the target deployment. In our Qdrant configuration, the relevant \texttt{vector\_storage} files are mode $0644$, so an ordinary unprivileged host account can map them. In our Milvus configuration, segment files are mode $0600$ and owned by the serving file owner. Access therefore requires that identity; in our Docker setup without user-namespace remapping, this corresponds to host UID~0. In the shared Faiss setting, the adversary requires read access to the same inode mapped by the worker, as provided to components that mount the same read-only index volume. None of these cases requires \texttt{ptrace}, kernel tracing, or access to the victim process itself. We verify this for the container deployment: with every capability dropped and a separate PID namespace, the adversary still maps the mode-$0600$ index while \texttt{ptrace} attaches fail with \texttt{ESRCH} and the victim's \texttt{/proc} entries remain invisible, so access follows the file owner's identity rather than privilege (Appendix~\ref{app:sharing}). Table~\ref{tab:livestore} summarizes the access prerequisite for each evaluated system.

\noindent\textbf{Operating conditions and channel asymmetry.}
The spatial and temporal channels have different operational requirements. Recovering a spatial routing footprint requires shared physical pages and, for cache-line monitoring, execution within the same LLC domain. The attacker does not need prior knowledge of the victim's LLC placement. When its own CPU affinity is unrestricted, it can sweep available LLC domains to locate the one carrying victim activity. Placing attacker and victim on disjoint LLC domains through exclusive CPU allocation removes this prerequisite on our evaluated AMD system.

Recovering the unordered spatial probe set is substantially more robust because it does not require reconstruction of fine-grained traversal timing. Recovering first-touch order additionally requires sufficiently stable execution and low interference. Request concurrency, intra-query parallelism, batching, and scheduling variation can degrade both channels to different degrees, but the temporal signal generally fails earlier. Section~\ref{sec:eval:l3bounds} measures these boundaries explicitly.

\noindent\textbf{Prior knowledge and offline calibration.}
The amount of semantic calibration depends on the target granularity:
\begin{itemize}
    \item \emph{Partition level:} The physical routing object is directly observable. If the system exposes or otherwise makes known the mapping from physical partitions to logical metadata values, the attacker can also identify the corresponding filter value. Without this mapping, the observation identifies only the physical partition or hash bucket.
    \item \emph{Semantic-region level:} The adversary maps observed IVF probe sets to application labels using its own known-label calibration queries. Section~\ref{sec:eval:enterprise} measures the required calibration data using labels defined outside the embedding pipeline.
    \item \emph{Exact-cell level:} Recovering the specific IVF cell requires no semantic labels. Assigning application-level meaning to that cell, however, requires an analogous mapping from cells to labels.
\end{itemize}

\noindent\textbf{Scope and deployment boundaries.}
Our threat model targets infrastructure in which physical index pages are intentionally shared among co-located components within a single tenant. It does not cover arbitrary cross-customer co-location in managed vector services. Deployments that separate customers into distinct physical index pages, processes without shared mappings, or separate hardware do not satisfy the shared-page prerequisite considered here.

We also exclude Prime+Probe attacks on nonshared index pages. Such attacks could remove the shared-page requirement, but they introduce a different observation primitive, including eviction-set construction and different noise characteristics. This paper instead isolates and measures the leakage that arises when retrieval components intentionally share the index itself.

\section{Attack Methodology}
\label{sec:method}

This section formalizes our side-channel attack on query-dependent ANN traversals, focusing on IVF as the primary example. Metadata-partition recovery relies on the coarse physical-routing signal described in Section~\ref{sec:prelim} and is evaluated separately in Section~\ref{sec:eval:partition}. Graph-based ANN search is analyzed in Section~\ref{sec:eval:general}. In IVF, traversal leakage manifests through two complementary mechanisms. \emph{Set narrowing} reconstructs the spatial footprint of a retrieval by identifying which inverted lists were traversed. \emph{Order pinning} further recovers their first-touch order, using temporal information to refine the candidate set toward the retrieved cell.

\subsection{Set Narrowing}

The adversary monitors the leading cache line of each nonempty inverted-list code array, deriving the corresponding offsets from the known index structure. For each victim retrieval, the attacker first flushes all monitored lines, allows the victim query to execute, and then measures the reload latency of each target against a calibrated cache-hit threshold. A fast reload is classified as evidence that the corresponding inverted list was scanned during the query.

Let $\mathcal{H}$ denote the set of cells whose monitored lines produce cache hits, representing the adversary's estimate of the probed IVF cells. By sparsity, only a small fraction of populated cells should appear in $\mathcal{H}$. By coverage, the retrieved cell $Y$ belongs to the true probe set. An accurate observation therefore reduces the candidate space for $Y$ from the full support of populated cells to approximately $n_{\text{probe}}$ candidates. With full set recall and ideal sparsity,
\[
\begin{aligned}
Y &\in \mathcal{H} && \text{with full set recall},\\
|\mathcal{H}| &\approx n_{\text{probe}} && \text{in the ideal sparse case}.
\end{aligned}
\]

The recovered candidate set serves two purposes. First, its composition forms a query-dependent spatial fingerprint that can be calibrated to application-level semantic labels, as evaluated in Section~\ref{sec:eval:enterprise} using labels defined outside the embedding pipeline. Second, $\mathcal{H}$ bounds the search space for finer exact-cell recovery. Semantic-region recovery relies only on unordered set membership and requires no reconstruction of the traversal timeline.

\subsection{Order Pinning}

Set narrowing identifies the active probe set but leaves traversal rank within that set unobserved. Conditioned on $Y \in \mathcal{H}$, a uniform random guess within $\mathcal{H}$ succeeds with probability $1/|\mathcal{H}|$. IVF exposes additional rank information because the selected cells are scanned in increasing centroid distance.

Let the ideal IVF traversal sequence for query $q$ be
\[
\pi(q) = \left(c_{(1)}, c_{(2)}, \ldots, c_{(n_{\text{probe}})}\right),
\]
where $c_{(1)}$ denotes the probed cell whose centroid is closest to the query embedding $q$. We define the traversal rank of the retrieved cell as
\[
R_Y = r \quad \text{if} \quad Y = c_{(r)}.
\]
Under ideal rank observation, predicting the first probed cell succeeds with probability $\Pr[R_Y=1]$, while selecting the first $k$ probed cells contains the retrieved cell with probability $\Pr[R_Y \leq k]$. These quantities define the ideal rank-based recovery ceiling available from traversal ordering, independent of measurement noise. Section~\ref{sec:eval:recover} measures this rank distribution and the corresponding ceiling across our evaluated IVF configurations.

\begin{figure}[t]
\centering
\includegraphics[width=0.99\columnwidth]{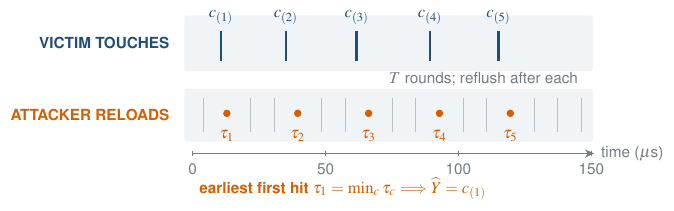}
\caption{Set narrowing and order pinning during a representative IVF search. Victim inverted-list accesses induce attacker cache hits.}
\label{fig:timeline}
\end{figure}

In practice, the adversary does not observe $\pi(q)$ directly. Instead, it estimates the first observed cache-hit time of each monitored list. Let $\tau_c$ denote the earliest polling round in which candidate cell $c$ produces a cache hit. The baseline order-pinning estimator predicts
\[
\hat{Y} = \arg\min_{c \in \mathcal{H}} \tau_c.
\]
More generally, sorting the candidates in $\mathcal{H}$ by ascending $\tau_c$ yields an estimated traversal ranking that can be evaluated using top-$k$ recovery. Figure~\ref{fig:timeline} illustrates the correspondence between victim list accesses and attacker first hits.

\subsection{Recovering First-Touch Order}

To estimate $\tau_c$, the adversary replaces the single post-execution measurement with timed Flush+Reload polling that runs concurrently with the victim. After flushing all monitored targets, the attacker repeatedly sweeps them during query execution. In each polling round, it reloads and times every target that has not yet produced a hit, then immediately flushes that line again. This re-flush removes the cache state introduced by the attacker's own reload, so a hit in a later round reflects a subsequent victim access. The first round in which target $c$ reloads below the cache-hit threshold defines its observed first-hit time $\tau_c$.

When the monitoring set is small, all targets can be swept repeatedly during a single victim execution. In our compact IVF configuration with $n_{\text{list}} \leq 128$, this single-phase probe observes one traversal directly, allowing exact-cell recovery to be evaluated from a single execution of the victim query.

As $n_{\text{list}}$ grows, a polling round over all monitored lists can become longer than the temporal separation between successive victim list scans. We therefore use a two-phase strategy to characterize fine-grained order leakage at larger scales. An initial execution performs set narrowing and obtains $\mathcal{H}$. Subsequent executions of the same query monitor only the surviving candidates in $\mathcal{H}$, reducing the duration of each polling round. In our large-scale experiments, this narrowed loop reaches approximately $0.8\,\mu$s per round. This replay requirement applies only to the large-scale order-pinning characterization. Set narrowing and the compact single-traversal configuration require only one victim execution.

Set narrowing recovers a post-query spatial footprint; order pinning must reconstruct transient temporal relationships, which is why it imposes the stricter timing and execution requirements that Section~\ref{sec:eval:l3bounds} evaluates under serving noise.

\subsection{Evaluation Metrics and Measurement Noise}

We evaluate set narrowing using two metrics. First, \emph{set recall},
\[
\Pr[Y \in \mathcal{H}],
\]
measures whether the recovered candidate set retains the retrieved cell. Second, the residual candidate support $|\mathcal{H}|$ measures how far the observation narrows the prior support over populated cells. Expressed as $\log_2 |\mathcal{H}|$, this quantity represents uniform-within-set ambiguity rather than a Shannon-entropy estimate.

We do not estimate mutual information over the probe-set output: individual probe patterns are frequently unique, so held-out discrete estimators are dominated by output sparsity.

For order pinning, we report empirical top-$k$ recovery of $Y$ and compare it with the ideal rank ceiling $\Pr[R_Y \leq k]$. The gap between measured recovery and this ceiling quantifies how much of the ideal ordering signal survives the measurement pipeline.

Timed recovery is affected by missed detections, false hits on idle lines, and timing jitter, so order reconstruction needs high per-line detection, a low false-positive rate, and jitter below the separation between successive list scans. Appendix~\ref{app:noise} models these effects and gives the probe-quality regime in which order recovery remains viable.

\section{Evaluation}
\label{sec:eval}

\begin{table*}[t]
\renewcommand{\arraystretch}{1.18}
\caption{The four retrieval routing granularities, ordered from coarse spatial routing to fine temporal recovery.}
\label{tab:grans}
\centering\footnotesize
\setlength{\tabcolsep}{4pt}
\begin{tabular}{@{}>{\raggedright\arraybackslash}p{1.35cm}
                >{\raggedright\arraybackslash}p{3.25cm}
                >{\raggedright\arraybackslash}p{2.55cm}
                >{\centering\arraybackslash}p{1.75cm}
                >{\raggedright\arraybackslash}p{3.25cm}
                >{\raggedright\arraybackslash}p{2.25cm}@{}}
\toprule
Granularity & Observed Routing Decision & Recovered Identity & Headline Recovery & Observation Requirements & Mitigation Cost \\
\midrule
\emph{Partition} & Metadata filter $\rightarrow$ physical segment & Physical partition or shard & $1.00^{\S}$ & Single retrieval; unsynchronized; set based & Scan all $P$ segments \\
\emph{Region} & Unordered set of probed IVF cells & Calibrated semantic region or domain & $0.38$ to $0.97^{*}$ & Single retrieval; unsynchronized; more robust under concurrent load & $14\times$ to $69\times$ full coverage \\
\emph{Exact Cell} & First-touch order of probed cells & Retrieved IVF cell & $0.33^{\ddagger}$ & Single traversal or replay; synchronized; fragile & $+2.5\%$ scan-order randomization \\
\emph{Document} & Fine-grained traversal structure & Retrieved document & $0.66^{\dagger}$ top-5 & Replay characterization; bounded by cell density & Corpus and layout dependent \\
\bottomrule
\end{tabular}\\[2pt]
{\footnotesize $^{\S}$$P=12$ routes in the live-store benchmark. If the physical-to-logical mapping is known, the corresponding logical routing key is also identified; where multiple keys hash to one partition, the observation identifies only the bucket. $^{*}$Range spans same-genre and cross-domain classification tasks. $^{\ddagger}$Single traversal at $n_{\text{list}}=128$ on the title workload; larger-scale temporal characterization uses replay. $^{\dagger}$Evaluated at $1.3$ documents per cell and reported as a mechanism-level bound rather than a deployment-robust headline.}
\end{table*}

We systematically evaluate the four granularities summarized in Table~\ref{tab:grans}, progressing from coarse spatial partitions to fine temporal sequences. The first four subsections examine what identity each routing signal exposes: an explicit physical route, a calibrated semantic region, an exact IVF cell, and individual documents under low cell occupancy. We then investigate three orthogonal dimensions:
\begin{itemize}
    \item How much information index-side observation exposes beyond external response metadata such as size and latency.
    \item Which side-channel signals withstand realistic serving concurrency and unsynchronized observation.
    \item How consistently these observations persist across serving frameworks, CPU microarchitectures, and ANN index families.
\end{itemize}

\subsection{Experimental Setup}
\label{sec:eval:setup}

Our primary testbed is a dual-socket \textbf{AMD EPYC 7742} server featuring Zen~2 cores. Each four-core CCX shares a $16$\,MiB, 16-way L3 cache. Unless otherwise specified, the attacker and victim threads are pinned to separate physical cores within the same CCX. The host reflects a shared, unhardened deployment with dynamic frequency scaling and hardware prefetchers enabled, without \texttt{isolcpus} or huge-page isolation. Flush+Reload reliably distinguishes cache hits from misses on this platform, with median reload latencies of $45$ and $540$ CPU cycles over $8{,}000$ calibration samples per class. We use a conservative timing threshold chosen to suppress false positives.

Our default knowledge base comprises $5{,}459$ machine learning security paper abstracts embedded with a 384-dimensional sentence encoder~\cite{reimers2019sbert}, using the corresponding paper titles as queries. Unless noted otherwise, the default IVF index uses $n_{\text{list}}=128$ and $n_{\text{probe}}=8$, yielding approximately $120$ populated cells with a random exact-cell baseline of $0.8\%$. All default IVF experiments use inner-product search over normalized embeddings. Experimental results use $100$ to $300$ independent trials per configuration unless stated otherwise. To verify that title-to-abstract semantic similarity does not introduce an artificial rank-ordering effect, we repeat the exact-cell experiment on $300$ diffuse questions generated by a local 3B Llama~3.2 model served through Ollama (\texttt{llama3.2:latest})~\cite{llama3,ollama_llama32}; the empirical rank ceiling remains statistically indistinguishable from that of the title workload.

The required observation budget depends on the targeted granularity. Spatial set recovery operates on a single victim retrieval. For compact configurations with $n_{\text{list}}\leq128$, the single-phase timed probe of Section~\ref{sec:method} captures one traversal directly. Larger temporal experiments use the two-phase replay protocol described in Section~\ref{sec:method}. We explicitly report replay budgets and treat those measurements as characterization of recoverable temporal leakage under repeated execution rather than as deployment-robust headlines.

\subsection{Partition Recovery: Explicit Routing}
\label{sec:eval:partition}

We begin with coarse-grained partition leakage, where retrieval identity is established explicitly through metadata routing rather than emergent vector geometry. Production vector databases commonly partition collections using structured attributes such as \texttt{customer}, \texttt{department}, or \texttt{matter\_id} to constrain filtered queries to a discrete physical partition or shard. When these routes map to distinct shared files or memory segments, monitoring physical access patterns reveals the selected physical route. If the mapping from physical segments to logical filter values is known to the adversary, observing the segment also identifies the corresponding filter value. If multiple keys hash into a shared partition, the attack instead identifies the hash bucket.

\noindent\textbf{Unmodified vector stores.}
Table~\ref{tab:livestore} evaluates partition recovery across native Faiss and unmodified Qdrant and Milvus deployments. In Qdrant, custom sharding exposes the target shard from a single victim query under both Flat and HNSW index backends, achieving top-1 recovery of $1.000$ in the default configuration and $0.995$ when shard capacity is increased by $20\times$. Milvus partition-key routing achieves top-1 recovery of $0.983$ from a single retrieval and $1.000$ when fifteen retrievals are aggregated. In Qdrant, the routed-shard signal therefore persists under both evaluated inner-index backends, showing that coarse shard recovery does not depend on the traversal details of those two backends.

\begin{table}[t]
\renewcommand{\arraystretch}{1.10}
\caption{Partition and shard recovery on native Faiss and unmodified vector stores.}
\label{tab:livestore}
\centering\scriptsize
\setlength{\tabcolsep}{2.5pt}
\begin{tabular*}{\columnwidth}{@{\extracolsep{\fill}}lllrr@{}}
\toprule
System & Routed Object & Index Type & Queries & Top-1 \\
\midrule
Faiss 1.7.2$^\dagger$ & Partition mmap & IVF & $1$ & $1.000$ \\
\addlinespace[2pt]
Qdrant 1.18.3 & Custom shard & Flat & $1$ & $1.000$ \\
              & Custom shard & HNSW & $1$ & $1.000$ \\
              & $20\times$ shard & HNSW & $1$ & $0.995$ \\
\addlinespace[2pt]
Milvus 2.5.27 & Partition key & IVF & $1$ & $0.983$ \\
              &               &     & $15$ & $1.000$ \\
\bottomrule
\end{tabular*}\\[-1pt]
{\scriptsize\raggedright $^\dagger$Per-partition segment model using native Faiss over a $100{,}000$ chunk corpus. Other rows represent unmodified deployments over twelve routes. Access prerequisites follow Section~\ref{sec:prelim}.\par}
\end{table}

\noindent\textbf{Scaling route cardinality.}
To isolate routing leakage from the specific twelve-route configurations, we scale a native per-partition Faiss index across $P\in\{128,256,512,1018\}$ over a $100{,}000$ chunk corpus. A single query isolates the physical partition with top-1 accuracy of $1.00$ across all values of $P$, including $P=1018$, where random guessing yields approximately $0.1\%$.

\noindent\textbf{Page residency as a passive cold-start channel.}
An adversary with file read permissions can query OS page-cache residency through nonblocking interfaces such as \texttt{mincore} or \texttt{preadv2(RWF\_NOWAIT)}. Although this approach identifies recently accessed segments without fine-grained cache timing, page residency is monotonic and cannot be reset by an unprivileged observer. It therefore succeeds during cold start but rapidly loses discriminative power as additional segments become resident. Flush+Reload provides the reset that page residency lacks and serves as our primary partition measurement primitive.

These findings establish the strongest exposure in our threat model. When an application explicitly routes sensitive metadata to distinguishable shared physical objects, the physical route is recoverable from a single retrieval without semantic calibration or fine temporal precision. Recovering the corresponding logical filter value additionally requires the physical-to-logical mapping described in Section~\ref{sec:prelim}.

\subsection{Region Recovery: Semantic Routing}
\label{sec:eval:semantic}

When a vector store does not perform explicit metadata routing, the unordered IVF probe set can still reveal a high-level semantic region. The relevant property is not whether an individual Voronoi cell has an intrinsic human-readable interpretation, but whether the query-dependent probe pattern aligns with an application-relevant label taxonomy. We therefore evaluate both the end-to-end cache attack and the structural alignment between labels and ANN routing.

As an initial baseline, geometric IVF cells capture topical structure in our default corpus. A retrieved cell predicts a TF-IDF topic with top-1 accuracy of $0.56$ at $42.6$ documents per cell, rising to $0.90$ as the cells become finer at $n_{\text{list}}=4096$. Against author-assigned OpenReview \texttt{primary\_area} labels with $53$ classes, defined independently of both embedding and clustering, cell identity achieves $0.33$ accuracy against approximately $2\%$ random. The central security question is whether unordered probe sets expose application labels in realistic knowledge bases.

\subsubsection{Enterprise Taxonomies and Single-Genre Controls}
\label{sec:eval:enterprise}

We construct a multi-domain enterprise knowledge base comprising $3{,}660$ chunks from three distinct sources: PubMedQA biomedical literature~\cite{jin2019pubmedqa}, ECtHR legal proceedings~\cite{chalkidis2019ecthr}, and Enron corporate communications~\cite{klimt2004enron}. Department labels are defined entirely outside the embedding pipeline. The adversary calibrates observed probe sets using labeled queries and is evaluated on held-out queries through stratified cross-validation.

From a single retrieval per query, the measured cache-hit set recovers the target department with top-1 accuracy of $\mathbf{0.97}$ and a $95\%$ confidence interval of $[0.94,0.98]$, against a $0.33$ random baseline. Relying only on the transient first-touch temporal feature reduces label recovery to $0.80$. Exact-cell isolation is unnecessary for this task because neighboring Voronoi cells frequently share the same departmental label. A balanced $4{,}500$ chunk replication achieves $0.973$ accuracy at set recall $0.993$.

The measurements above run native in-process Faiss. On an unmodified Milvus v2.5.27 deployment serving the same balanced knowledge base, a co-located container recovers the department at $\mathbf{0.969}$ $[0.935,0.982]$ from one retrieval and one probe round, against $0.964$ for a paired native-Faiss arm replaying the identical query sequence over Milvus' own inverted lists. The serving stack does attenuate the spatial channel, lowering set recall from $0.943$ to $0.830$ and precision against the true probe set to $0.53$, but a department is a majority vote over roughly thirteen observed cells and absorbs both the missing and the spurious ones (Appendix~\ref{app:milvus}).

To verify that recovery does not arise purely from cross-genre stylistic differences, we evaluate finer taxonomies within single-source corpora. We divide the LEDGAR legal contract corpus~\cite{tuggener2020ledgar,chalkidis2022lexglue} into its ten most frequent provision types, partition ECtHR legal facts by the ECHR article at issue, and group PubMedQA abstracts by MeSH topic. End-to-end classification within a single source ranges from $0.38$ to $0.68$. The LEDGAR deployment reaches $\mathbf{0.68}$ against a $0.125$ majority baseline, while the eight-class ECtHR benchmark reaches $\mathbf{0.38}$ at set recall $0.997$.

These differences reflect label-to-index alignment rather than corpus genre alone. LEDGAR cells are more strongly aligned with contract provision labels than ECtHR cells are with article labels. Similarly, relabeling one fixed index from five coarse Usenet groups to eighteen finer subclasses reduces perfect-probe recovery from $0.79$ to $0.60$, while corpus contents, embeddings, and index structure remain unchanged.

\begin{figure}[t]
\centering
\includegraphics[width=\columnwidth]{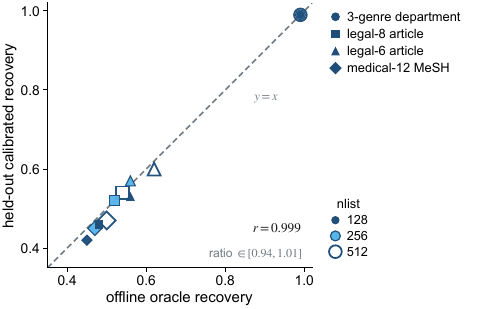}
\caption{Held-out calibration using the true IVF probe set versus the corresponding full-corpus cell-to-label oracle.}
\label{fig:oracle}
\end{figure}

Figure~\ref{fig:oracle} makes this relationship explicit. Across twelve label and index configurations, held-out recovery using the true probe set closely matches the corresponding full-corpus oracle map, with a ratio of $0.94$ to $1.01$ and Pearson $r=0.999$. The oracle is a full-corpus reference that captures the label-to-index alignment available to this mapping procedure. It is not an attacker capability. The adversary instead estimates this mapping using known-label queries. Five labeled calibration queries from a target department yield $0.71$ to $0.87$ recovery, while $10$ to $20$ queries restore $0.95$ to $0.97$. Without calibration examples for a held-out department, the classifier cannot name that department.

Semantic-region recovery also scales to larger indices. On a $100{,}000$ chunk PubMedQA index with $n_{\text{list}}=2048$, Flush+Reload narrows the $2{,}048$ IVF cells to an average of $8.5$ candidate cells with set recall $0.997$. Temporal order recovery on the same index falls to top-1 $0.257$ because shorter inter-list scan intervals are harder for the timed probe to resolve. This contrast reinforces the central distinction between the two channels: spatial set recovery depends primarily on membership in a sparse probe footprint, whereas exact-cell recovery depends on transient timing precision.

\subsection{Exact-Cell Recovery: Temporal Refinement}
\label{sec:eval:recover}

Unordered set narrowing bounds the candidate space but does not identify the retrieved cell. In our default index, a perfect probe set contains $n_{\text{probe}}=8$ candidates, so uniform within-set guessing succeeds at $0.125$. Measured Flush+Reload narrows approximately $120$ populated cells to an average of $13.3$ candidates at set recall $0.92$, while uniform within-set guessing reaches only $0.04$ top-1. Exact-cell recovery therefore requires the traversal-order signal formalized in Section~\ref{sec:method}.

The rank distribution defines an algorithmic recovery ceiling independent of cache measurement. On the replay build, the first probed cell contains the retrieved result with probability $0.61$, while the first three probed cells contain it with probability $0.86$. Against a controlled replay of the exact ordered access sequence, timed Flush+Reload reaches top-1 $0.56$ and top-3 $0.76$, showing that the probe can recover most of the available ordering signal under favorable timing.

\begin{table}[t]
\renewcommand{\arraystretch}{1.10}
\caption{Recovery of the retrieved IVF cell from unordered spatial and ordered temporal observations.}
\label{tab:main}
\centering\scriptsize
\setlength{\tabcolsep}{2.4pt}
\begin{tabular*}{\columnwidth}{@{\extracolsep{\fill}}p{2.85cm}rrrr@{}}
\toprule
Observation Mode & Set Recall & Mean $|C|$ & Cell Top-1 & Cell Top-3 \\
\midrule
\multicolumn{5}{@{}l}{\emph{Unordered Footprint Only}}\\[-1pt]
Perfect probed set & $1.000$ & $8.0$ & $0.125^\dagger$ & N/A \\
Measured Flush+Reload set & $0.920$ & $13.3$ & $0.040^\dagger$ & N/A \\
\midrule
\multicolumn{5}{@{}l}{\emph{First-Touch Temporal Order}}\\[-1pt]
Analytical rank ceiling & $1.000$ & N/A & $0.610$ & $0.860$ \\
Measured replayed sequence & $0.995$ & N/A & $0.560$ & $0.760$ \\
Native Faiss ($R=200$) & $0.990$ & $8.3$ & $0.450$ & $0.760$ \\
\textbf{Native Faiss (single traversal)} & $\mathbf{1.000}$ & N/A & $\mathbf{0.330}$ & N/A \\
\midrule
\multicolumn{5}{@{}l}{\emph{Observable Baseline}}\\[-1pt]
Response size and latency & N/A & N/A & $0.027$ & N/A \\
\bottomrule
\end{tabular*}\\[1pt]
{\scriptsize\raggedright $K\approx120$ populated cells with random exact-cell baseline $0.8\%$. $^\dagger$Uniform within-set guess. Replay and native Faiss benchmarks use separate index builds with corresponding rank ceilings. The single-traversal row is the primary threat-model result; $R=200$ characterizes temporal recovery when the same victim query is executed repeatedly.\par}
\end{table}

Against native in-process \texttt{IndexIVFFlat.search()} with Faiss \texttt{OnDiskInvertedLists}, a single retrieval recovers the retrieved cell with top-1 accuracy of $\mathbf{0.33}$, approximately $41\times$ above random guessing. Repeating the same query with $R=200$ permits denser temporal sampling and raises recovery to $0.45$, corresponding to approximately $76\%$ of that build's rank ceiling. Querying abstracts with their own titles is a near-duplicate mapping, so we repeat the measurement on diffuse LLM-written questions over the same index. A paired campaign covering both workloads at both repeat widths shows that the diffuse penalty falls on the rank ceiling rather than on the probe: the ceiling drops from $0.5953$ to $0.520$ ($p=0.011$), while end-to-end recovery is statistically indistinguishable between workloads at either width, and each workload retains the same fraction of its own ceiling (Appendix~\ref{app:workload}).

Query replay should not be conflated with the operational requirements of spatial set recovery. A repeat-width sweep shows that a single traversal is the most efficient operating point in terms of victim executions, while repeated execution is useful for characterizing recoverable temporal capacity at higher sampling resolution. Exact-cell recovery is therefore possible from a single execution, but it remains substantially more timing-sensitive than semantic-region recovery.

\subsection{Document Recovery and Structural Bounds}
\label{sec:eval:l4}
\label{sec:eval:scale}
\label{sec:eval:corpusscale}

The finest target granularity is the identity of the retrieved document. We treat document recovery as a mechanism limit rather than a primary deployment headline because identifying a cell approaches identifying a document only when cell occupancy approaches one.

Across controlled IVF configurations spanning $128$ to $4096$ cells and $5{,}459$ to $36{,}708$ documents, spatial set recovery remains stable, with recall between $0.99$ and $1.00$ and candidate counts close to $n_{\text{probe}}$. Order pinning remains between $0.42$ and $0.56$ across most configurations, degrading when very short inverted lists compress multiple successive accesses into one polling interval.

All ranking inputs are attacker-computable: the cache trace supplies the recovered cell order, while
the mapped index supplies the centroids and stored vectors. We use the centroid of the
earliest-touched cell as a surrogate for the unavailable query embedding; no victim query embedding
or victim-computed query-to-document score is used (Appendix~\ref{app:scale}). Under this ranking, top-5 document recovery improves as mean cell occupancy declines, rising from $0.06$ at approximately $43$ documents per cell to $0.66$ at $1.3$ documents per cell. Holding $n_{\text{list}}=4096$ fixed while expanding the corpus to $36{,}708$ chunks raises mean occupancy to $9.0$ documents per cell and reduces top-5 recovery to $0.34$. When $n_{\text{list}}$ scales with corpus size according to the standard Faiss sizing heuristic, document top-5 recovery remains between $0.19$ and $0.25$ across the evaluated corpus sizes.

These results establish a structural boundary. Spatial region leakage persists as the corpus grows because the probe set remains sparse, whereas document recovery depends on how closely cell occupancy approaches document-level granularity. We therefore report the $0.66$ result as a mechanism-level bound in an unusually sparse-cell regime rather than as a general production vulnerability.

\subsection{Comparison with Observable Outputs}
\label{sec:eval:baseline}

A hardware side channel is most consequential when it adds information beyond what ordinary service outputs already reveal. We therefore compare our attack with a deliberately strong response-side baseline that combines execution latency with output-correlated size features. We train two models using query-disjoint validation splits: an \emph{isolated} observer given the byte and token length of the top-1 retrieved chunk, and a \emph{response} observer given aggregate size features over the ten returned chunks. These models provide an upper reference for output-correlated leakage without assuming that every deployment exposes these quantities directly to a passive network observer.

The response baseline is already strong for coarse labels when document lengths correlate with class. In the enterprise corpus, response features recover department at $0.915$, compared with $0.97$ from the cache channel. Across twelve MeSH categories, the baseline reaches $0.365$, while on the more length-uniform ECtHR task it reaches $0.248$, compared with $0.38$ from cache monitoring.

The gap becomes substantially larger at finer granularities. From a single retrieval, exact-cell recovery reaches $0.33$ from the cache trace but only $0.027$ from response size and timing. At document granularity, the response observer reaches top-5 accuracy of only $0.003$. Coarse semantic labels can therefore correlate strongly with ordinary outputs, while the cache trace adds substantially more distinguishing signal at finer routing granularities.

Partition recovery presents an even clearer contrast. The physical partition is recovered at or near $1.00$ from a single query, while size-and-latency inference degrades substantially as route cardinality grows. Suppressing response-correlated size leakage would address this baseline, but it would not remove the independent index access-pattern channel.

\subsection{Robustness under Serving Conditions}
\label{sec:eval:l3bounds}

\begin{figure*}[t]
\centering
\includegraphics[width=\textwidth]{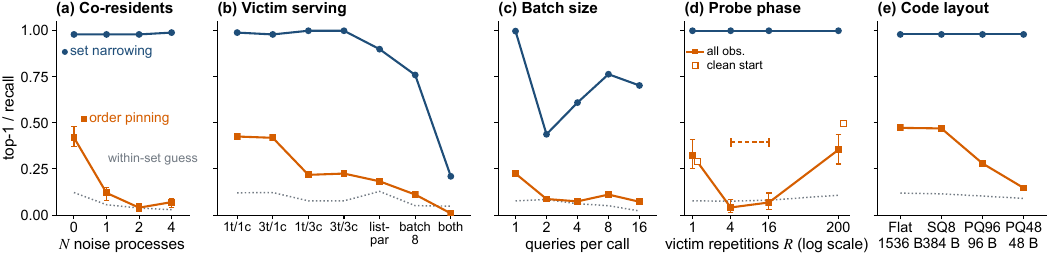}
\caption{Impact of serving conditions on spatial and temporal side-channel evidence. Circular markers denote spatial set metrics, square markers denote temporal order recovery, and dotted lines indicate uniform within-set baselines. Each subplot is evaluated against its own index configuration and rank ceiling.}
\label{fig:bounds}
\end{figure*}

Production execution effects degrade temporal correspondence earlier than they erase spatial set membership. Figure~\ref{fig:bounds} summarizes the boundaries this imposes.

\noindent\textbf{Concurrent co-resident load.}
We evaluate concurrent query execution with $N\in\{0,1,2,4\}$ background processes querying the same shared index on separate cores of one CCX. A single concurrent worker removes much of the first-touch temporal signal because accesses from multiple processes become indistinguishable in the shared cache state. The unordered spatial set remains substantially more stable, although heavier concurrent activity enlarges the observed candidate set and reduces classification precision.

\noindent\textbf{Thread placement and execution parallelism.}
Order pinning relies on a stable correspondence between traversal rank and first-touch timing. We evaluate OpenMP thread count, victim core placement, Faiss \texttt{parallel\_mode}, and request batching over a fixed index. Increasing the worker thread count while keeping execution on one core produces negligible change. Allowing a serving thread to execute across three physical cores removes roughly half of the temporal signal, while intra-query list parallelism and request batching degrade it further. Under combined batching and list-parallel execution, spatial set recall eventually falls to $0.21$. Temporal recovery therefore benefits from execution paths in which memory accesses retain a stable relationship to traversal order.

\noindent\textbf{Vector compression and memory layout.}
Production systems frequently apply vector quantization. Across a $32\times$ range of list sizes, spatial set narrowing remains comparatively stable across raw and compressed layouts. Order pinning survives raw and scalar-quantized representations but degrades under Product Quantization because shorter list scans reduce the temporal separation between successive first touches. The rank ceiling remains strong and even increases slightly, so the lost recovery reflects reduced temporal separability rather than weaker algorithmic ordering.

These findings refine the hierarchy in Table~\ref{tab:grans}. Spatial routing footprints are not immune to operational noise, but they remain observable under conditions that remove useful temporal ordering. The set channel itself degrades once sufficient parallel activity substantially densifies the monitored footprint.

\subsection{Free-Running Observation and Attribution}
\label{sec:eval:arrival}

The preceding evaluations synchronize the monitoring window with victim execution. Removing that
assumption and letting the adversary poll continuously separates two objectives: decoding the
semantic region of observed retrieval activity, and attributing that activity to a designated victim
when multiple query streams share the index.

\noindent\textbf{Unsynchronized arrival detection.}
The adversary continuously sweeps all $n_{\text{list}}$ list heads, recording timestamps and hit counts per iteration, while the victim independently records execution windows for evaluation only. Without background traffic, the detector identifies $96.9\%$ of victim queries at $99.0\%$ precision. Detection occurs approximately $321\,\mu$s after query start, which is later than the approximately $0.19$\,ms native IVF traversal. A free-running detector therefore cannot retroactively arm a high-resolution temporal probe for the same one-shot query, although it remains useful for persistent activity and post-query spatial observation.

\noindent\textbf{Asynchronous region decoding.}
We evaluate the free-running spatial probe against a $4{,}500$ chunk enterprise index, requiring one department prediction per detected event. Without background traffic, the adversary identifies the department of $0.94$ to $0.95$ of victim retrievals without query-window synchronization, compared with approximately $0.96$ in the synchronized setting. With four concurrent background workers querying the same index, victim-query department recovery remains $0.921$, while stream-level recovery remains $0.956$. Although the attacker observes only part of the active probe set in free-running mode, region classification aggregates evidence across multiple cells and therefore tolerates an incomplete spatial footprint.

\noindent\textbf{Victim attribution under concurrent traffic.}
Decoding an observed retrieval does not identify who issued it. Under $N=0,1,2,4$ background streams, the fraction of attacker outputs that both belong to the designated victim and carry the correct semantic class falls from $0.97$ to $0.48$, $0.32$, and $0.20$. These values closely track the victim's share of aggregate retrieval traffic, $1.00$, $0.47$, $0.31$, and $0.19$, multiplied by the event-level decoding rate. Varying the background request rate causes attribution accuracy to track the resulting traffic
share. Once several indistinguishable query streams share the same index structures, blind
free-running timing therefore carries little ownership information beyond that share.

Persistent structure can provide an association cue when the victim differs from background streams
in partition coherence or request rate, but equally persistent workloads remain ambiguous
(Appendix~\ref{app:coherent}).

\subsection{Session-Level Trajectory Reconstruction}
\label{sec:eval:agentic}

Per-query region leakage can compound when retrievals form a coherent multi-hop reasoning session. We evaluate trajectory reconstruction assuming that the observations have already been associated with one session, complementing the attribution limits measured above.

We evaluate $150$ six-hop IRCoT~\cite{trivedi2023ircot} trajectories, generated by the same local Llama~3.2 model served through Ollama (\texttt{llama3.2:latest})~\cite{llama3,ollama_llama32} that writes each follow-up query from the retrieved context, across $12$ semantic regions of the enterprise corpus. We compare independent per-hop decoding with a Viterbi sequence decoder whose transition probabilities come from the geometry of the shared index.

Without background traffic, one spatial observation per retrieval reconstructs the complete trajectory at $0.99$ exact match. Under four concurrent query streams, independent decoding falls to $0.007$ because moderate per-hop error compounds across six decisions, while the sequence decoder reaches $0.39$ to $0.43$ with one observation per hop and $0.61$ to $0.63$ with nine. Appendix~\ref{app:agentic} shows that uniform, coherence-only, prior-only and shuffled controls do not explain the gain, so session structure amplifies noisy region observations without removing the attribution limit established above.

\subsection{Generality across Stacks, Hardware, and Algorithms}
\label{sec:eval:general}

We finally examine which aspects of access-pattern leakage persist across software stacks, microarchitectures, and ANN structures.

\noindent\textbf{Physical memory sharing is the prerequisite.}
Mappings through the same pathname, hardlinks to the same inode, and hardlinks retained after
unlinking the original pathname all produce measurable leakage, whereas byte-identical private
copies produce no detectable hits, including across separate containers
(Appendix~\ref{app:sharing}). The channel requires physical index sharing rather than matching file
contents.

\noindent\textbf{A second serving stack and microarchitecture.}
Against a standalone Milvus deployment, which serves serialized Faiss IVF indices through Knowhere,
spatial set monitoring narrows $101$ cells to $10.9$ candidates at recall $0.75$, while useful
first-touch ordering disappears behind the approximately $400$\,ms serving stack
(Appendix~\ref{app:milvus}). On an Intel Core i9-14900K, spatial recovery again remains near
perfect while temporal recovery reaches about half of the corresponding rank ceiling, against
roughly three quarters on AMD Zen~2 (Appendix~\ref{app:uarch}).

\noindent\textbf{Generalization to graph-based ANN search.}
Native Faiss HNSW leaks a semantic region from live \texttt{IndexHNSWFlat.search()} at top-1
$0.375$, rising to $0.525$ once a Faiss-matching traversal exposes the graph adjacency that Faiss
does not memory-map (Appendices~\ref{app:hnswseed} and~\ref{app:hnswtimed}). Because graph nodes are
documents, expansion order can reach document identity directly, but only under a padded adjacency
layout. Faiss' native packing places several node adjacency records on one page, prefetching merges their
observations, and document recovery falls from top-5 $0.433$ to $0.049$ while region recovery is
nearly unchanged (Appendix~\ref{app:hnswsweeps}).

Across every serving stack, index family, microarchitecture, corpus scale and code layout we evaluate, query-dependent routing produces a sparse spatial footprint that outlives fine temporal ordering. This asymmetry is the evaluation's central result.

\section{Discussion and Defenses}
\label{sec:discussion}

The computational cost of defense mirrors the robustness hierarchy of the side channel. Because traversal ordering can be disrupted without altering the set of evaluated candidates, fine-grained temporal leakage is comparatively inexpensive to suppress. Spatial membership presents a different challenge. As long as a query traverses a query-dependent subset of shared physical index pages, the touched memory footprint continues to reveal routing information. Hiding this spatial footprint therefore requires either reducing the dependence between memory access patterns and the query or eliminating physical observability across trust boundaries.

\subsection{Defenses}
\label{sec:defenses}
\noindent\textbf{Disrupting temporal correspondence.}
Randomizing the order of the selected IVF cells preserves the returned top-$k$ and adds only $2.5\%$
latency, while reducing calibrated exact-cell recovery from $0.437$ to $0.147$, approximately the
set-only level. Batching and parallel execution can create similar incidental temporal disruption
but are not formal defenses. Index dynamics are not a defense either: appending documents leaves the
calibrated cell-to-label map intact, and retraining the coarse quantizer forces a recalibration that
about $30$ labeled queries restore (Appendix~\ref{app:churn}).

\begin{figure}[t]
\centering
\includegraphics[width=\columnwidth]{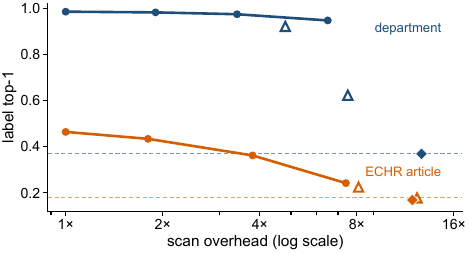}
\caption{Semantic-label recovery under increasing query-independent coverage, read with an ideal observer so that what remains is the information carried by the defended routing pattern.}
\label{fig:defense}
\end{figure}

\noindent\textbf{Masking spatial routing.}
Reordering cannot hide the unordered probe set. Figure~\ref{fig:defense} shows that partial
query-independent coverage leaves substantial semantic leakage, while full coverage approaches the
majority baseline at $14\times$ to $69\times$ end-to-end latency (Appendix~\ref{app:defcurve}). Explicit metadata routing has the
same structure: hiding the selected partition requires querying all partitions, a fixed
query-independent superset, or an oblivious traversal~\cite{pacmann2024,stefanov2013pathoram}.

\noindent\textbf{Removing the observation prerequisite.}
Private index pages, or access controls that prevent the adversary from mapping the serving inode,
remove the shared-page Flush+Reload channel. Separating attacker and victim into disjoint LLC
domains removes the tested cache observation on our AMD system, although file-based page-residency
leakage remains possible when the attacker can still open the index. Appendix~\ref{app:sharing}
gives the deployment controls and Appendix~\ref{app:defense} their measured costs, including
retrieval-parameter tuning and the limits of victim-side detection.

\subsection{Limitations and Scope}

\noindent\textbf{Attribution.}
The channel identifies retrieval activity more readily than its owner. Without an external query
window or a distinguishing workload feature, designated-victim attribution follows traffic mixing
among concurrent streams; persistent structure helps only when competing workloads differ.

\noindent\textbf{Fine-grained recovery.}
Exact-cell recovery requires stable first-touch timing and degrades under concurrency, migration,
parallelism, batching, and compact layouts. Document recovery additionally requires low cell
occupancy; under Faiss-style corpus sizing its top-5 recovery remains $0.19$ to $0.25$, so we treat
the $0.66$ sparse-cell result as a mechanism-level bound.

\noindent\textbf{Coverage.}
Our IVF experiments primarily exercise Faiss directly and through Milvus' Knowhere/Faiss serving
path; Qdrant validates coarse partition routing and native Faiss HNSW provides a second ANN family.
We evaluate AMD Zen~2 and Intel Raptor Lake CPUs and corpora up to $100{,}000$ chunks; ARM,
GPU-resident indices~\cite{johnson2021faissgpu}, and additional vector engines remain future work.

\subsection{Conclusion}
\label{sec:conclusion}

Vector retrieval derives its performance from query-dependent pruning, and in shared-index deployments this pruning leaves query-dependent physical access patterns whose privacy implications follow a clear hierarchy. Coarse spatial routing is the most robust leakage we observe: explicit metadata routing exposes physical partitions from a single retrieval, while unordered ANN probe sets can reveal calibrated semantic regions and remain observable without synchronized query windows. Fine temporal routing can expose finer retrieval identity, including exact IVF cells and, under favorable layouts, document-level information, but degrades much earlier under concurrency, thread migration, compact layouts, and serving noise.

This empirical asymmetry also determines defense cost. Scan order can be randomized at only $2.5\%$ latency overhead because retrieval correctness depends on which cells are searched rather than their evaluation order. Hiding spatial routing is substantially more expensive because it requires reducing the dependence between the query and the accessed set, incurring $14\times$ to $69\times$ latency under full coverage in our experiments, or removing shared physical observability across trust domains. Shared-index deployments should therefore treat access-pattern privacy as part of the security cost of sharing one physical ANN index.

\bibliographystyle{plain}
\bibliography{reference}

\appendix
\section*{Open Science}
All code and data for this paper are open source and available at
\url{https://osf.io/qz92m/overview?view_only=9b81f7c5002541bf82391471e865dcf8}: the Flush+Reload probes, the
victim drivers for Faiss, Milvus, Qdrant and the partitioned-segment model, the index builders, and
the analysis scripts behind the reported tables, together with the measurement data we retain from
these runs. All evaluation corpora derive from public datasets; no artifact is withheld, and none requires confidential data.

\section{Temporal Probe Calibration and Measurement Details}

This appendix collects the measurement details needed to interpret temporal order recovery. We first model the effect of detection error and timing jitter, then explain the non-monotonic repeat-width result, and finally quantify why larger IVF configurations require repeated victim executions for order characterization even though spatial set recovery remains single-retrieval.

\subsection{Measurement-Noise Model}
\label{app:noise}

A real timed probe observes the first-hit time $\tau_c$ imperfectly. An accessed line is detected with probability $p_{\text{det}}$, an idle line produces a false positive with probability $p_{\text{fp}}$, and observed timing is perturbed by jitter. We model the observed access time of the rank-$k$ candidate as
\[
t_k = k g + \mathcal{N}(0,\sigma),
\]
where $g$ is the temporal gap between successive list scans and $\sigma$ captures probe jitter. We independently inject false positives among the $n_{\text{list}}-n_{\text{probe}}$ idle cells and apply the same earliest-observed-candidate estimator used by the attack.

The ratio $\sigma/g$ determines how much of the ideal traversal order survives measurement. When jitter approaches or exceeds the separation between successive list scans, distinct traversal ranks become difficult to distinguish even if individual accesses remain detectable. False positives are particularly damaging because the attack selects the earliest observed candidate from a large set of otherwise idle targets.

Across this model, approaching the rank-based recovery ceiling requires approximately $p_{\text{fp}}\lesssim1\%$, $p_{\text{det}}\gtrsim0.8$, and $\sigma\lesssim g$. These conditions are not universal thresholds for Flush+Reload. They characterize the measurement regime in which the ordering signal available in our IVF configurations remains recoverable and motivate the serving-condition experiments in Section~\ref{sec:eval:l3bounds}.

\subsection{Repeat Width and Probe Phase}
\label{app:rsweep}

Each arm of the repeat-width sweep in Section~\ref{sec:eval:recover} uses a native single-phase timed Flush+Reload capture on the same rebuilt $5{,}459$-document index with $n_{\text{list}}=128$, $n_{\text{probe}}=8$, and an idle CCX. Each arm contains $150$ trials and uses an index whose exact-cell rank ceiling is $0.561$. Only the victim's back-to-back repetition count $R$ changes.

The pooled result is non-monotonic in $R$, but the effect is explained by probe phase rather than by repetition itself. Every trace contains an attacker-visible indicator of this phase: the polling round in which its first cache hit appears. A first hit in round $0$ indicates that the initial flush sweep overlapped a traversal already in progress. Such overlap produces an enlarged candidate set, many lines tied at polling round $0$, and the retrieved cell displaced behind that tied group. A later first hit indicates a cleaner start in which the attacker observes more of the traversal after arming the probe.

Table~\ref{tab:rsweep} separates these cases. The phase analysis pools the $R\in\{4,16\}$ arms with three additional $300$-trial captures of each width on an idle CCX, yielding $2{,}094$ trials at $n_{\text{list}}=128$.

\begin{table}[t]
\renewcommand{\arraystretch}{1.1}
\centering\scriptsize
\caption{Repeat width, probe phase, and the balanced-enterprise replication in a common schema.}
\label{tab:rsweep}
\label{tab:rphase}
\label{tab:entr1}
\setlength{\tabcolsep}{2.5pt}
\begin{tabular*}{\columnwidth}{@{\extracolsep{\fill}}llccccc@{}}
\toprule
Scope & $R$ / Phase & Set & Top-$1$ & $95\%$ CI & $|C|$ & Share \\
\midrule
native & $1$ / all    & $1.000$ & $0.325$ & $[.252, .408]$ & $13.0$ & --- \\
       & $4$ / all    & $1.000$ & $0.041$ & $[.015, .085]$ & $13.3$ & --- \\
       & $16$ / all   & $1.000$ & $0.068$ & $[.032, .119]$ & $12.4$ & --- \\
       & $200$ / all  & $1.000$ & $0.354$ & $[.277, .435]$ & $9.3$  & --- \\
\addlinespace[2pt]
phase  & $1$ / clean      & --- & $0.292$          & $[.21, .39]$ & $13.2$ & $100\%$ \\
       & $4,16$ / overlap & --- & $0.010$          & ---          & $13.1$ & $73\%$  \\
       & $4,16$ / clean   & --- & $\mathbf{0.394}$ & $[.35, .44]$ & $8.4$  & $27\%$  \\
       & $200$ / overlap  & --- & $0.027$          & ---          & $12.3$ & $25\%$  \\
       & $200$ / clean    & --- & $0.496$          & $[.40, .59]$ & $8.3$  & $75\%$  \\
\addlinespace[2pt]
enterprise & $1$ / all   & $0.993$ & $0.973$ & $[.935, .982]$ & $13.8$ & --- \\
           & $200$ / all & $0.987$ & $0.988$ & $[.966, .996]$ & $9.8$  & --- \\
\bottomrule
\end{tabular*}
\vspace{2pt}
{\scriptsize\raggedright \emph{Note.} Native and phase top-$1$ denote exact-cell recovery; enterprise top-$1$ denotes department recovery. ``Overlap'' indicates the first hit occurs in round $0$; ``clean'' indicates round $\ge 4$. Intervals are binomial $95\%$ CIs, and $|C|$ denotes mean candidate count.\par}
\end{table}

The poor overlap cases do not simply reverse the traversal order. A mirrored estimator that selects the latest first hit reaches only $0.02$, while a query-disjoint rank-calibrated estimator that learns the winner's most likely observed position reaches $0.10$ against an approximately $0.08$ within-set guess. In overlap traces, the retrieved cell is instead displaced toward the middle of the observed ranking. Its mean normalized rank is $0.52$ at $R=4$, compared with $0.16$ at $R=1$.

Filtering on the attacker-visible phase indicator is more effective. The clean subset reaches $0.394$ for the pooled $R\in\{4,16\}$ traces and $0.496$ at $R=200$. Because only $27\%$ of the intermediate-width observations are clean, this filtering increases the number of victim executions required for one useful order observation. Explicitly arming the probe on a query boundary moves the clean fraction from $0.17$ to $0.32$ and pooled top-1 from $0.080$ to $0.137$ at $R=16$, consistent with the same explanation.

The enterprise rows provide the single-query replication used in Section~\ref{sec:eval:enterprise}. They use a rebuilt balanced $4{,}500$-chunk knowledge base, $300$ trials, and the same observation protocol. Their purpose is to show that region recovery does not depend on the repeated execution used to characterize fine order leakage.

\subsection{Probe Budget at Larger Index Scales}

The two-phase probe is used only once $n_{\text{list}}\geq256$. Its measurement budget is determined by how long the attacker needs to detect and order the monitored candidates, not by the duration of one native search.

At $n_{\text{list}}=128$, the single-phase probe sweeps all $128$ targets in $38.8\,\mu$s when measured without a victim. First hits within one trial span a mean of $4.8$ polling rounds, so a traversal is observed over approximately $0.19$\,ms, comparable to the duration of one native search on this build. This is the configuration used for the single-traversal exact-cell result in Section~\ref{sec:eval:recover}.

At larger $n_{\text{list}}$, phase A first recovers the candidate set and phase B polls only the approximately $n_{\text{probe}}$ surviving candidates. A phase-B round takes approximately $0.8\,\mu$s, but detecting every traversed list requires $2{,}700$ to $3{,}900$ rounds, or approximately $2.1$ to $3.2$\,ms. The reason is that detection is lossy: a list missed during one traversal can be observed on a later repetition of the same query.

A phase B of only a few tens of rounds, approximately $30\,\mu$s, typically observes one or two lists and cannot reconstruct a useful ranking. At $n_{\text{list}}\geq512$, such short captures remain near the within-set guessing level even while set recall remains $1.00$. High set recall therefore does not imply that the temporal ordering has been measured accurately.

We use $4096$ phase-B rounds, approximately $3.3$\,ms, with a minimum count of $2$ and the monitored line placed at half list depth. Phase A uses $20$ counting rounds below $n_{\text{list}}=1024$ and $6$ rounds at or above it, balancing under-sampling against consuming too much of the victim's activity window. Because the resulting phase B lasts more than an order of magnitude longer than one traversal, every exact-cell measurement at $n_{\text{list}}\geq256$ uses a repeating victim with $R=200$. Set narrowing does not inherit this requirement.

\section{Partition-Recovery Details}

This appendix collects three controls for explicit physical routing. The first asks whether OS page residency provides an alternative observation channel. The second tests whether the cache probe remains usable as route cardinality approaches one thousand partitions. The third validates that Qdrant shard recovery persists under both a flat scan and an HNSW-backed shard.

\subsection{The Page-Residency Syscall Observer}
\label{app:syscall}

The partition adversary of Section~\ref{sec:eval:partition} can also observe page residency through the kernel rather than through cache timing. We run native Faiss searches over $P=12$ per-partition segments while a forked observer maps every segment read-only and uses \texttt{mincore} to identify pages that have become resident since its previous observation.

This signal works only while the index is cold. The observer identifies the routed partition on approximately half of the first ten queries. Over queries $10$ to $50$, accuracy falls to $0.075$ against a $0.083$ random baseline, and over the remaining queries it reaches $0.00$. By that point, $94\%$ of observations contain no newly resident page and mean segment residency has risen from $0.35$ to $1.00$.

The observer also lacks a reliable reset mechanism. Calling \texttt{posix\_fadvise(POSIX\_FADV\_DONTNEED)} over all twelve segments between queries makes only approximately $0.4\%$ of their pages nonresident because the victim continues to hold the mappings. Accuracy over $200$ queries with this reset attempt is $0.01$.

Page residency therefore records accumulated segment use but cannot provide the repeated reset required for long-running observation. Flush+Reload supplies that reset and makes the routed partition observable after the index has already become warm.

\subsection{Probing at Customer-Scale \texorpdfstring{$P$}{P}}
\label{app:audit}

The large-$P$ experiment in Section~\ref{sec:eval:partition} uses offsets from the exact served index. \texttt{OnDiskInvertedLists} offsets need not be reproduced across an independently rebuilt index, but this does not add an attacker requirement: the attacker maps the same served file, so its monitored offsets are consistent with the victim mapping by construction. Logical labels are used only to establish evaluation ground truth.

At large route cardinality, OS readahead becomes the main probe artifact. With many small segments, touching one monitored line can fault neighboring segment pages into memory through readahead~\cite{gruss2019pagecache}. Under the naive sequential probe at approximately $10^3$ partitions, this artifact leaves $398$ partitions apparently active and reduces top-1 recovery to $0.00$.

We suppress this observer-induced artifact by mapping the segments with \texttt{MADV\_RANDOM} and probing them in a victim-independent order. Top-1 partition recovery returns to $1.00$. The two probe variants agree for $P\leq256$ and diverge only near $P\approx10^3$. Readahead therefore bounds the scale of the naive measurement procedure, not the underlying physical-routing signal.

\subsection{Qdrant under Flat and HNSW Backends}
\label{app:qdrantidx}

Qdrant's optimizer builds a vector index for a segment once it crosses the configured \texttt{indexing\_threshold}. With vector indexing disabled in our tested deployment, each shard is searched through the populated prefix of a preallocated \texttt{vector\_storage/vectors/chunk\_0.mmap}. This configuration is favorable to a set observer because a flat scan touches the populated vector range.

We therefore repeat the shard-key experiment after forcing HNSW indexing. The on-disk layout then changes: an indexed segment stores vectors in an exactly sized \texttt{vector\_storage/matrix.dat} together with \texttt{vector\_index/graph.bin} and \texttt{links\_compressed.bin}. The attacker monitors the file containing the shard's vectors in the corresponding layout. In the tested Qdrant 1.18.3 deployment, these files are mode $0644$.

Table~\ref{tab:qdrantidx} reports $200$ observations per configuration over $12$ custom shard keys, with one victim retrieval per observation and random top-1 accuracy $0.083$. The final row enlarges each shard so that HNSW prunes aggressively and touches only a subset of its vector storage.

\begin{table}[t]
\renewcommand{\arraystretch}{1.12}
\centering\scriptsize
\setlength{\tabcolsep}{2pt}
\caption{Shard-key recovery on Qdrant~1.18.3 with and without an HNSW vector index.}
\label{tab:qdrantidx}
\begin{tabular*}{\columnwidth}{@{\extracolsep{\fill}}lrccc@{}}
\toprule
index & points/shard & top-1 & top-3 & set recall \\
\midrule
disabled & $110$ to $209$ & $1.000$ & $1.000$ & $1.000$ \\
HNSW & $110$ to $209$ & $1.000$ & $1.000$ & $1.000$ \\
HNSW & $2000$ to $4200$ & $0.995$ & $0.995$ & $1.000$ \\
\bottomrule
\end{tabular*}
\par\vspace{2pt}\raggedright\scriptsize
Each row contains $200$ observations over $12$ shard keys. The monitored vector files are \texttt{chunk\_0.mmap} without indexing and \texttt{matrix.dat} with HNSW.
\end{table}

The route-to-file observation is effectively diagonal in all three tested configurations. The coarse signal therefore identifies the routed shard independently of whether these two evaluated Qdrant configurations use a flat scan or HNSW inside that shard. This result concerns the physical shard. Interpreting it as a logical shard key additionally requires the physical-to-logical mapping described in Section~\ref{sec:prelim}.

\section{Semantic-Region Calibration and Alignment}

The region attack depends on a different property from explicit metadata routing. IVF cells need not possess intrinsic semantic labels. What matters is whether their query-dependent probe patterns align with an application label vocabulary. We therefore separate two questions: whether IVF geometry carries semantic structure at all, and how closely held-out attacker calibration approaches the semantic structure available from the full corpus.

\subsection{Semantic Content of IVF Cells}
\label{app:semantic}

Table~\ref{tab:semantic} sweeps the IVF granularity underlying the topic-recovery measurements in Section~\ref{sec:eval:semantic}. Topic labels are independent TF-IDF clusters over title and abstract text and are not used to train the embedding model or construct the ANN index. ``Topic acc.'' predicts the retrieved top-1 document's topic from the majority topic of its retrieved cell, while the information-gain column reports $H(T)-H(T\mid Y)$.

The purpose of this experiment is diagnostic rather than attacker-facing. It quantifies how the semantic content of a physical IVF cell changes as $n_{\text{list}}$ increases, before adding either known-label calibration or cache-measurement noise.

\begin{figure}[t]
\centering
\includegraphics[width=\columnwidth]{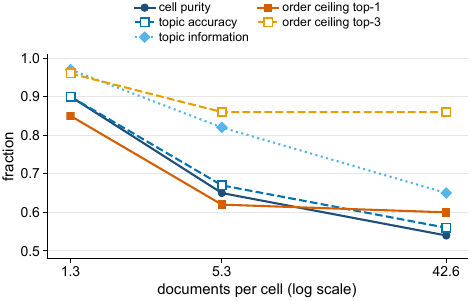}
\caption{Semantic content and ideal rank-based exact-cell ceilings as IVF cells become finer. Semantic structure increases with finer cells, while the available traversal-order signal remains strong across the evaluated granularities.}
\label{fig:semantic}
\end{figure}

\begin{table}[t]
\renewcommand{\arraystretch}{1.08}
\caption{Semantic and rank-ceiling measurements underlying Fig.~\ref{fig:semantic}.}
\label{tab:semantic}
\centering\scriptsize
\setlength{\tabcolsep}{3pt}
\begin{tabular*}{\columnwidth}{@{\extracolsep{\fill}}lccc@{}}
\toprule
metric & $n_{\text{list}}=128$ & $1024$ & $4096$ \\
\midrule
documents/cell & $42.6$ & $5.3$ & $1.3$ \\
cell purity & $.54$ & $.65$ & $.90$ \\
topic accuracy & $.56$ & $.67$ & $.90$ \\
topic information & $3.40$\,b ($65\%$) & $4.30$\,b ($82\%$) & $5.08$\,b ($97\%$) \\
order top-1 ceiling & $.60$ & $.62$ & $.85$ \\
order top-3 ceiling & $.86$ & $.86$ & $.96$ \\
\bottomrule
\end{tabular*}
\par\vspace{2pt}\raggedright\scriptsize
Topic information is $H(T)-H(T\mid Y)$, reported in bits and as a fraction of $H(T)$. Order entries are ideal rank-based recovery ceilings rather than measured cache accuracy.
\end{table}
\subsection{Calibration under Index Churn}
\label{app:churn}

A deployed index is not static. We separate the two regimes production stores actually exercise, appending documents to an existing index and retraining the coarse quantizer, and evaluate both at the coarse-quantizer level without a cache probe, because the question concerns the calibrated map rather than the measurement. Offsets are taken from a live memory-mapped index and resolved against the new file's byte extents.

\noindent\textbf{Appending documents changes nothing.}
Adding $5$, $10$ and $20\%$ more documents without retraining leaves department recovery at $0.987$ against a base of $0.9867$, whether the adversary reuses its stale offsets, re-derives them from its own mapping, or recalibrates from scratch. A relocated list's old offset falls into free space rather than inside another list, so no observation is mis-attributed and the adversary loses coverage, from $8.0$ to $5.4$ observed cells, without losing accuracy. The appended documents win $13$, $25$ and $56$ of $600$ retrievals while changing the retrieved \emph{department} in none of them. This holds for documents drawn from departments the map already covers; a genuinely new department is a different question that our corpus cannot pose.

\noindent\textbf{Retraining forces recalibration.}
Retraining the quantizer collapses recovery to the majority baseline, $0.383$. Re-deriving offsets without recalibrating is then worse than leaving them alone, because $67$ to $76$ of $128$ offsets point inside a different cell. The cost is attributable to renumbering rather than to churn: retraining with \emph{zero} new documents reproduces $0.9867$ at the original seed, which yields a bit-identical build, and gives $0.205$ to $0.408$ at four other seeds. Recalibration is inexpensive, with five labeled queries per department restoring $0.936$ to $0.954$ and ten restoring $0.971$ to $0.976$.

Index dynamics therefore impose a resynchronization cost on the adversary rather than acting as a defense. Which regime a given store exercises depends on whether its compaction path retrains the coarse quantizer, which we do not measure.

\subsection{Recovery against the Full-Corpus Oracle Map}
\label{app:align}

Table~\ref{tab:align} gives the twelve points underlying Fig.~\ref{fig:oracle}. We compare held-out calibration with a full-corpus cell-to-label majority map across four label axes and three IVF granularities. The experiment uses the true probe sets produced by the coarse quantizer, so cache-measurement noise is excluded. Its purpose is to isolate the relationship between label-to-index alignment and the semantic recovery available from the routing structure.

The \emph{oracle} column is an evaluation-only full-corpus reference constructed using the complete labeled corpus. It is not an attacker capability. The \emph{held-out} column uses the same calibration procedure as the attack, evaluated with $20$ repeats of stratified $5$-fold query-disjoint cross-validation in which no test-query label is included in calibration.

One possible confound is chunk-level leakage across folds. The enterprise-building pipeline can create up to three chunks from one source document, so sibling chunks may otherwise appear on opposite sides of a split. Re-keying the folds by the source document of the retrieved chunk leaves the three-department result at $0.9874$, compared with $0.9875$ under chunk-keyed splitting; the clause library moves from $0.8195$ to $0.8181$; and the two Usenet labelings move from $0.7853$ and $0.6016$ to $0.7825$ and $0.5991$. The largest change is $0.003$. A stricter variant that also holds out the query chunk's source document produces no further meaningful change.

The stability is consistent with what the classifier learns. Calibration constructs a cell-to-label map over the IVF routing structure rather than a per-document classifier, so the presence of one sibling chunk does not directly determine a test document's prediction.

Across the twelve configurations, held-out recovery divided by the full-corpus reference remains in $[0.94,1.01]$ over absolute recovery levels from approximately $0.42$ to $0.99$. Pearson correlation between the two is $r=0.999$. Normalized mutual information between cell and label assignments does not show the same clear monotonic relationship with recoverability, with Spearman $\rho=0.41$, $p=0.19$, and $n=12$.

\begin{table*}[t]
\renewcommand{\arraystretch}{1.10}
\centering\footnotesize
\setlength{\tabcolsep}{8pt}
\caption{Full-corpus alignment reference and held-out semantic calibration underlying Fig.~\ref{fig:oracle}.}
\label{tab:align}
\begin{tabular}{@{}lrrrrrr@{}}
\toprule
label axis (classes) & $n_{\text{list}}$ & majority & NMI & oracle & held-out & held./oracle \\
\midrule
3-source dept.\ (3) & $128$ & $0.34$ & $0.37$ & $0.99$ & $0.99$ & $1.00$ \\
                    & $256$ & $0.34$ & $0.34$ & $0.99$ & $0.99$ & $1.00$ \\
                    & $512$ & $0.33$ & $0.30$ & $0.99$ & $0.99$ & $1.00$ \\
\addlinespace[2pt]
legal-8 article (8) & $128$ & $0.18$ & $0.32$ & $0.48$ & $0.46$ & $0.96$ \\
                    & $256$ & $0.18$ & $0.32$ & $0.52$ & $0.52$ & $1.00$ \\
                    & $512$ & $0.19$ & $0.34$ & $0.54$ & $0.54$ & $1.01$ \\
\addlinespace[2pt]
legal-6 article (6) & $128$ & $0.23$ & $0.30$ & $0.56$ & $0.53$ & $0.96$ \\
                    & $256$ & $0.24$ & $0.29$ & $0.56$ & $0.57$ & $1.01$ \\
                    & $512$ & $0.23$ & $0.30$ & $0.62$ & $0.60$ & $0.98$ \\
\addlinespace[2pt]
medical-12 MeSH (12) & $128$ & $0.09$ & $0.27$ & $0.45$ & $0.42$ & $0.95$ \\
                      & $256$ & $0.09$ & $0.29$ & $0.47$ & $0.45$ & $0.96$ \\
                      & $512$ & $0.09$ & $0.31$ & $0.50$ & $0.47$ & $0.94$ \\
\bottomrule
\end{tabular}
\par\vspace{2pt}\raggedright\scriptsize
``Majority'' is the label-frequency baseline. ``Oracle'' uses the full labeled corpus to construct the cell-to-label majority map, while ``held-out'' uses query-disjoint calibration. NMI is reported as a comparator and is not the fitted quantity.
\end{table*}

These controls support the interpretation used in Section~\ref{sec:eval:enterprise}: the routing structure determines how much semantic alignment is available, while the attacker estimates that structure from known-label observations and incurs an additional loss when the probe itself is noisy.

\section{Exact-Cell and Document Scaling}

This appendix separates two scaling axes that affect the finest leakage granularities. First, we vary IVF granularity at a fixed corpus size to reduce the mean number of documents per cell. Second, we grow the corpus under both a fixed fine-grained index and an index whose $n_{\text{list}}$ scales with corpus size. The temporal probe-budget issue associated with these larger configurations is reported separately above.

\subsection{Query Workload and the Rank Ceiling}
\label{app:workload}

Section~\ref{sec:eval:recover}'s headline workload queries each abstract with its own title, a
near-duplicate mapping. We therefore ran a paired campaign covering both workloads at both repeat
widths on one index, with the diffuse arm drawn from LLM-written questions over the same corpus.
Absolute levels are specific to a build and a query set, as elsewhere in this paper, so each cell is
also expressed as a fraction of its own query set's rank ceiling, which is the comparable quantity.

\begin{table}[t]
\renewcommand{\arraystretch}{1.05}
\centering\scriptsize
\caption{Exact-cell recovery for title and diffuse workloads at two repeat widths, measured on one
index in a single campaign.}
\label{tab:workload}
\setlength{\tabcolsep}{2.4pt}
\begin{tabular*}{\columnwidth}{@{\extracolsep{\fill}}lccccc@{}}
\toprule
workload & $R$ & top-1 & $95\%$ CI & top-3 & \% of ceiling \\
\midrule
title   & $1$   & $0.423$ & $[.367,.481]$ & $0.747$ & $71$ \\
        & $200$ & $0.410$ & $[.354,.468]$ & $0.767$ & $69$ \\
\addlinespace[2pt]
diffuse & $1$   & $0.380$ & $[.325,.438]$ & $0.720$ & $73$ \\
        & $200$ & $0.417$ & $[.360,.475]$ & $0.707$ & $80$ \\
\bottomrule
\end{tabular*}\\[-1pt]
{\scriptsize\raggedright $n=300$ per cell at $n_{\text{list}}=128$. The rank ceiling is $0.595$
for the title workload and $0.520$ for the diffuse workload on this index.\par}
\end{table}

The only difference that reaches significance is the ceiling itself, $0.5953$ against $0.520$
(Fisher $p=0.011$). End to end the two workloads are indistinguishable, at $p=0.32$ for a single
traversal and $p=0.93$ at $R=200$, and the diffuse workload retains at least as large a fraction of
its own ceiling. A diffuse query is therefore harder to align with the index partition, not harder
to observe.

\subsection{Document-Level Narrowing versus Cell Granularity}
\label{app:scale}

Every row of Table~\ref{tab:scale} is a native timed Flush+Reload capture on the same CCX, allowing comparisons across configurations without changing cache placement. Each row contains $300$ trials at $n_{\text{probe}}=8$. ``Ceiling'' denotes the build-specific ideal rank-based exact-cell ceiling, while ``order top-1'' and ``order top-3'' report measured cell recovery.

The ``doc top-5'' column ranks documents using only attacker-computable inputs. The cache trace
supplies the recovered cell order, while the mapped index supplies the centroids and stored vectors.
We use the centroid of the \emph{earliest-touched} cell as a surrogate for the unavailable query
embedding; no victim query embedding or victim-computed query-to-document score is used. The column
is therefore an attack result rather than an oracle bound.

The current ``doc top-5'' column reports the document-level metric used in Section~\ref{sec:eval:l4}. Corpus samples in the scaling experiment are nested and anchored on the original $5{,}459$-document corpus. Across the order measurements, top-1 confidence intervals are within approximately $\pm0.05$.

\begin{figure*}[t]
\centering
\includegraphics[width=\textwidth]{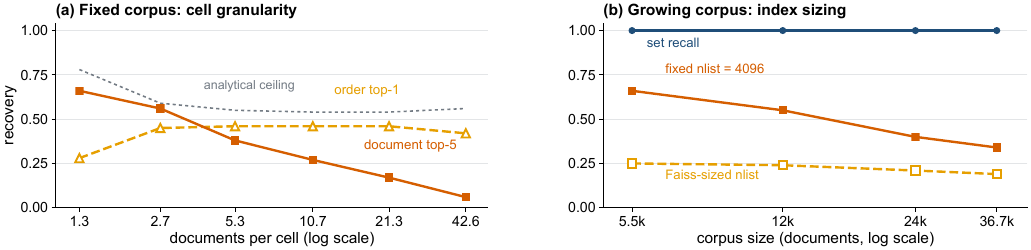}
\caption{Document-level narrowing across IVF granularity and corpus scale. Panel (a) varies mean cell occupancy at fixed corpus size. Panel (b) compares a fixed fine-grained index with indices whose $n_{\text{list}}$ scales with corpus size.}
\label{fig:scale}
\end{figure*}

\begin{table*}[t]
\renewcommand{\arraystretch}{1.12}
\caption{Exact measurements underlying Fig.~\ref{fig:scale}. Each row contains $300$ native trials.}
\label{tab:scale}
\label{tab:corpusscale}
\centering\footnotesize
\setlength{\tabcolsep}{4.4pt}
\begin{tabular*}{\textwidth}{@{\extracolsep{\fill}}lrcccccc@{}}
\toprule
configuration & docs/cell & ceiling & set recall & candidates & order top-1 & order top-3 & doc top-5 \\
\midrule
\multicolumn{8}{@{}l}{\textit{Fixed corpus $N=5{,}459$; vary $n_{\text{list}}$}} \\
$n=128$ & $42.6$ & $0.56$ & $0.99$ & $8.3$ & $0.42$ & $0.76$ & $0.06$ \\
$n=256$ & $21.3$ & $0.54$ & $0.99$ & $8.0$ & $0.46$ & $0.76$ & $0.17$ \\
$n=512$ & $10.7$ & $0.54$ & $1.00$ & $8.0$ & $0.46$ & $0.80$ & $0.27$ \\
$n=1024$ & $5.3$ & $0.55$ & $1.00$ & $8.1$ & $0.46$ & $0.74$ & $0.38$ \\
$n=2048$ & $2.7$ & $0.59$ & $1.00$ & $8.8$ & $0.45$ & $0.77$ & $0.56$ \\
$n=4096$ & $1.3$ & $0.78$ & $1.00$ & $11.6$ & $0.28$ & $0.68$ & $0.66$ \\
\midrule
\multicolumn{8}{@{}l}{\textit{Growing corpus; hold $n_{\text{list}}=4096$ fixed}} \\
$N=5{,}459$ & $1.3$ & $0.78$ & $1.00$ & $11.5$ & $0.35$ & $0.66$ & $0.66$ \\
$N=12{,}000$ & $2.9$ & $0.64$ & $1.00$ & $8.6$ & $0.48$ & $0.81$ & $0.55$ \\
$N=24{,}000$ & $5.9$ & $0.56$ & $1.00$ & $8.1$ & $0.52$ & $0.74$ & $0.40$ \\
$N=36{,}708$ & $9.0$ & $0.53$ & $1.00$ & $8.1$ & $0.56$ & $0.81$ & $0.34$ \\
\midrule
\multicolumn{8}{@{}l}{\textit{Growing corpus; size $n_{\text{list}}$ using the Faiss $\sqrt{N}$ rule}} \\
$N=5{,}459$ ($n=512$) & $10.7$ & $0.54$ & $1.00$ & $8.0$ & $0.43$ & $0.72$ & $0.25$ \\
$N=12{,}000$ ($n=872$) & $13.8$ & $0.53$ & $1.00$ & $8.0$ & $0.54$ & $0.76$ & $0.24$ \\
$N=24{,}000$ ($n=1239$) & $19.4$ & $0.53$ & $1.00$ & $8.0$ & $0.52$ & $0.79$ & $0.21$ \\
$N=36{,}708$ ($n=1533$) & $23.9$ & $0.53$ & $1.00$ & $8.0$ & $0.51$ & $0.80$ & $0.19$ \\
\bottomrule
\end{tabular*}
\end{table*}

At fixed corpus size, set recovery remains near perfect while reducing mean cell occupancy from $42.6$ to $1.3$ documents per cell. Exact-cell order recovery remains between $0.42$ and $0.46$ through $n_{\text{list}}=2048$, then falls to $0.28$ at $4096$, where very short lists reduce temporal separability. The current document-level metric moves in the opposite direction, increasing from top-5 $0.06$ to $0.66$ as cells approach single-document occupancy.

Two independent captures of the $N=5{,}459$, $n_{\text{list}}=4096$ configuration yield document top-5 values of $0.663$ and $0.660$. The difference across the rows is therefore dominated by the index configuration rather than repeat-capture variation.

\subsection{Corpus-Scale Measurements}
\label{app:corpusscale}

The remaining two blocks of Table~\ref{tab:scale} separate fixed index granularity from index sizing that grows with the corpus. Holding $n_{\text{list}}=4096$ fixed while increasing the corpus from $5{,}459$ to $36{,}708$ documents raises mean occupancy from $1.3$ to $9.0$ documents per cell. The current document top-5 metric correspondingly decreases from $0.66$ to $0.34$, while set recall remains $1.00$.

The more representative scaling experiment grows $n_{\text{list}}$ with corpus size using the Faiss $\sqrt{N}$ sizing rule. Mean cell occupancy then remains substantially above one document per cell, increasing from $10.7$ to $23.9$ across the evaluated corpus sizes. Under these configurations, document top-5 remains between $0.19$ and $0.25$, while measured exact-cell top-1 remains between $0.43$ and $0.54$.

These measurements separate the two fine-grained leakage mechanisms. Sparse set recovery remains stable across both scaling axes. Exact-cell recovery is primarily limited by temporal measurement fidelity, while document-level narrowing additionally depends on how far cell occupancy approaches one document per cell.

\section{Observable-Output Baseline}

This appendix specifies the response-side baselines used in Section~\ref{sec:eval:baseline}. The purpose is not to assume that every deployment exposes the same quantities to a passive observer, but to compare the index-side channel against deliberately informative output-correlated features under identical queries, folds, and classifiers.

\subsection{Observation Model and Classifier}
\label{app:respmodel}

We evaluate two response-side feature sets. The \emph{isolated} observer receives length features associated with the top-1 retrieved chunk, while the \emph{response} observer aggregates length information across the ten returned chunks. For each feature set, the ``+ latency'' variant additionally includes a scan-volume latency proxy with $5\,\mu$s of jitter. All models use identical query-disjoint folds and the same gradient-boosted classifier, so differences reflect the observation model rather than the train-test split.

\begin{figure}[t]
\centering
\includegraphics[width=\columnwidth]{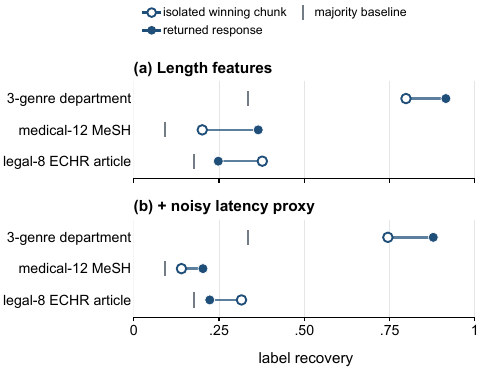}
\caption{Response-side baselines evaluated on identical query-disjoint folds. Open and filled markers denote the \emph{isolated} and \emph{response} feature sets of Section~\ref{sec:eval:baseline}; gray ticks denote the majority-class baseline.}
\label{fig:response}
\end{figure}

\begin{table}[t]
\renewcommand{\arraystretch}{1.12}
\centering\scriptsize
\setlength{\tabcolsep}{3pt}
\caption{Exact response-side baseline measurements underlying Fig.~\ref{fig:response}.}
\label{tab:respmodel}
\begin{tabular*}{\columnwidth}{@{\extracolsep{\fill}}lccc@{}}
\toprule
metric & dept. & MeSH & ECHR \\
\midrule
classes & $3$ & $12$ & $8$ \\
majority & $.335$ & $.093$ & $.177$ \\
isolated length & $.798$ & $.201$ & $\mathbf{.377}$ \\
isolated + latency & $.745$ & $.140$ & $.316$ \\
response length & $\mathbf{.915}$ & $\mathbf{.365}$ & $.248$ \\
response + latency & $.878$ & $.203$ & $.223$ \\
\bottomrule
\end{tabular*}
\par\vspace{2pt}\raggedright\scriptsize
Length denotes the corresponding length feature. ``+ latency'' adds the $5\,\mu$s-jitter scan-volume proxy. All entries use the same queries, folds, and classifier.
\end{table}

Aggregation helps when class identity shifts the mean retrieved-chunk length. The three-source enterprise corpus and twelve-class MeSH task exhibit this property, so aggregating multiple returned chunks averages away part of the per-chunk variation. The ECHR corpus is more length-uniform, and aggregation instead dilutes the weaker information available in one chunk.

The distinction becomes important at document granularity. An observer explicitly handed the winning chunk's own length can exploit document-specific length variation, reaching top-5 $0.834$ on the $5{,}459$-document corpus. That feature is stronger than the aggregate response observation used for our passive baseline. When the attacker instead simulates each candidate's complete top-$k$ response and predicts document identity from the resulting response length, top-5 falls to $0.003$ over $5{,}459$ documents and $0.001$ over $36{,}708$. We therefore report the response aggregate, rather than direct access to the winning chunk's private length, as the relevant comparison in Section~\ref{sec:eval:baseline}.

\section{Robustness under Serving Conditions}

This appendix provides the measurements underlying Fig.~\ref{fig:bounds}. The experiments vary co-resident activity, victim thread placement, list-level parallelism, request batching, stored-code layout, and probe phase. Because exact-cell recovery depends on build-specific rank ceilings, each comparison is interpreted within its own index build rather than by comparing absolute recovery across independently constructed indices.

\subsection{Conditions That Break Temporal Correspondence}
\label{app:bounds}

Figure~\ref{fig:bounds} combines measurements from Appendices~\ref{app:rsweep}, \ref{app:paired}, and \ref{app:concurrency}. Error bars are $95\%$ bootstrap confidence intervals where available. The paired serving experiment reports uncertainty through paired differences in Table~\ref{tab:threads}, while the remaining panels use their own capture-specific baselines.

The dotted reference in each temporal panel is the uniform within-set guessing rate $1/|C|$. Falling below this reference does not necessarily imply absence of signal because a systematically reversed or displaced ranking can remain informative. The repeat-width experiment in Appendix~\ref{app:rsweep} is the main example, which is why we evaluate attacker-visible probe phase separately rather than interpreting raw top-1 alone.

\subsection{Concurrent Co-Resident Load}
\label{app:concurrency}

We repeat the timed attack at $n_{\text{list}}=128$ while $N\in\{0,1,2,4\}$ background processes continuously query the same shared index on separate cores of the attacker's CCX. Each row contains $300$ trials. The background processes are not synchronized with the timed probe.

The two channels respond differently. Set recall remains at least $0.977$, although the observed candidate set expands from $8.2$ to $34.6$ as background retrievals touch additional lists that cannot be assigned to one query. Temporal order degrades much earlier: top-1 falls from $0.42$ without background traffic to $0.12$ with one co-resident and to $0.04$ to $0.07$ with two or four. The cache trace merges first touches from all processes sharing the monitored lines, weakening the correspondence between the designated victim's traversal rank and observed first-hit time.

\begin{table}[t]
\renewcommand{\arraystretch}{1.12}
\caption{Concurrent-load measurements underlying Fig.~\ref{fig:bounds}a.}
\label{tab:concurrency}
\centering\scriptsize
\setlength{\tabcolsep}{2.7pt}
\begin{tabular*}{\columnwidth}{@{\extracolsep{\fill}}rccc@{}}
\toprule
$N$ & set/$|C|$ & order top-1 & order top-3 \\
\midrule
$0$ & $.98/8.2$ & $.42\,[.37,.48]$ & $.82\,[.76,.85]$ \\
$1$ & $.98/17.9$ & $.12\,[.08,.15]$ & $.26\,[.21,.31]$ \\
$2$ & $.98/26.3$ & $.04\,[.02,.06]$ & $.10\,[.07,.14]$ \\
$4$ & $.99/34.6$ & $.07\,[.04,.09]$ & $.13\,[.09,.17]$ \\
\bottomrule
\end{tabular*}
\par\vspace{2pt}\raggedright\scriptsize
Each row contains $300$ trials at $n_{\text{list}}=128$. Brackets denote $95\%$ bootstrap confidence intervals.
\end{table}

\subsection{Paired Serving-Parallelism Design}
\label{app:paired}

Changes in temporal recovery caused by thread placement are small enough that an unpaired comparison can be confounded by build and placement variation. We therefore use a paired design for the serving-parallelism experiment. Victim and attacker remain on fixed cores of one CCX, every configuration uses a bit-identical index, and replicate $r$ presents the same query sequence to every serving configuration. A fixed $k$-means seed with single-threaded training and insertion preserves centroid assignments and per-list offsets across rebuilds. Configuration order is rotated across replicates.

Differences are bootstrapped over paired queries and additionally tested with an exact McNemar test. The principal unbatched configurations use twelve replicates of $300$ paired trials, giving $3{,}600$ paired observations. More expensive batched configurations use two or three replicates.

\begin{table*}[t]
\renewcommand{\arraystretch}{1.12}
\caption{Exact-cell recovery under serving parallelism and stored-code layout. Panel (a) uses a paired serving experiment; panel (b) is an independent code-layout capture.}
\label{tab:threads}
\centering\footnotesize
\begin{minipage}[t]{0.61\textwidth}
\centering
\textbf{(a) Serving parallelism and batching}\\[3pt]
\setlength{\tabcolsep}{2.8pt}
\begin{tabular*}{\linewidth}{@{\extracolsep{\fill}}ccccccccl@{}}
\toprule
thr. & cores & \texttt{pm} & batch & set & cand. & top-1 & \% ceil. & paired drop \\
\midrule
1 & 1 & 0 & 1 & 0.99 & 8.3 & $\mathbf{0.426}$ & 76 & N/A \\
3 & 1 & 0 & 1 & 0.98 & 8.2 & 0.419 & 75 & $0.007\,[-0.01,0.02]$ \\
1 & 3 & 0 & 1 & 1.00 & 13.0 & 0.218 & 39 & $0.207\,[0.19,0.23]$ \\
3 & 3 & 0 & 1 & 1.00 & 13.0 & 0.225 & 40 & $0.193\,[0.17,0.22]$ \\
3 & 3 & 1 & 1 & 0.90 & 7.8 & 0.183 & 33 & $0.235\,[0.21,0.26]$ \\
3 & 3 & 1 & 8 & 0.21 & 20.7 & 0.009 & 2 & $0.402\,[0.37,0.44]$ \\
\bottomrule
\end{tabular*}
\end{minipage}
\hfill
\begin{minipage}[t]{0.36\textwidth}
\centering
\textbf{(b) Stored vector code}\\[3pt]
\setlength{\tabcolsep}{3.0pt}
\begin{tabular*}{\linewidth}{@{\extracolsep{\fill}}lrrrrrr@{}}
\toprule
code & B/vec & KB/list & set & cand. & top-1 & \% ceil. \\
\midrule
\texttt{IVFFlat} & 1536 & 65.4 & 0.98 & 8.4 & 0.473 & 79 \\
\texttt{IVF\_SQ8} & 384 & 16.4 & 0.98 & 8.7 & 0.470 & N/A \\
\texttt{IVF\_PQ}$_{96}$ & 96 & 4.1 & 0.98 & 9.7 & 0.280 & N/A \\
\texttt{IVF\_PQ}$_{48}$ & 48 & 2.0 & 0.98 & 11.1 & 0.147 & 23 \\
\bottomrule
\end{tabular*}
\end{minipage}
\end{table*}

The paired contrasts separate thread count from core placement. Moving from one to three worker threads while retaining one victim core produces almost no change, with $432$ discordant trials favoring one thread and $407$ favoring three out of $3{,}600$. Expanding the victim from one to three physical cores produces a much larger shift, with $985$ discordant trials favoring the single-core configuration and $239$ favoring the three-core configuration. Three threads on three cores similarly produce $626$ versus $164$ discordant pairs relative to one thread on one core.

These comparisons should be interpreted within the same build. The paired index has an exact-cell rank ceiling of $0.561$, while the independent build used elsewhere has a ceiling near $0.595$. The independently captured $n_{\text{list}}=128$ row in Table~\ref{tab:scale}, constructed from the same index as this paired experiment, agrees at approximately $0.42$.

The stored-code experiment isolates a different effect. Set recall remains approximately $0.98$ as vector representations shrink from $1536$ to $48$ bytes per vector, while order top-1 falls from $0.473$ to $0.147$. The corresponding rank ceiling remains strong and increases slightly across the evaluated code layouts, so the loss is consistent with shorter per-list scans reducing temporal separation rather than with weaker algorithmic rank bias.

\subsection{Request Batching}

Table~\ref{tab:paired} isolates batching with three victim threads on three cores, \texttt{parallel\_mode}$=0$, and $n_{\text{list}}=128$. Because a batch contains several independent retrievals, the reference set itself expands with batch size. Set recall and candidate count must therefore be interpreted together rather than treating recall alone as a fixed-denominator leakage metric.

\begin{table}[t]
\renewcommand{\arraystretch}{1.08}
\caption{Order and set recovery across batch sizes in the paired serving experiment.}
\label{tab:paired}
\centering\scriptsize
\setlength{\tabcolsep}{2.2pt}
\begin{tabular*}{\columnwidth}{@{\extracolsep{\fill}}rrcccc@{}}
\toprule
batch & reps & set/$|C|$ & order & throughput & paired drop \\
\midrule
$1$ & $8$ & $.998/13.0$ & $.225$ & $1.00\times$ & N/A \\
$2$ & $3$ & $.438/11.9$ & $.087$ & $1.61\times$ & $.324\,[.29,.36]$ \\
$4$ & $3$ & $.610/16.4$ & $.074$ & $1.91\times$ & $.337\,[.30,.37]$ \\
$8$ & $3$ & $.764/19.7$ & $.111$ & $2.65\times$ & $.300\,[.27,.33]$ \\
$16$ & $2$ & $.703/45.6$ & $.072$ & $2.71\times$ & $.345\,[.30,.39]$ \\
\bottomrule
\end{tabular*}
\par\vspace{2pt}\raggedright\scriptsize
All rows use three threads, three cores, \texttt{parallel\_mode}$=0$, and $n_{\text{list}}=128$. Paired drops are relative to batch $1$ with $95\%$ bootstrap intervals. Median per-call latency rises from $216\,\mu$s at batch $1$ to $1.27$\,ms at batch $16$, while amortized per-query latency falls from $216$ to $79\,\mu$s.
\end{table}

Temporal recovery drops sharply after the first batching step and remains low thereafter. The spatial interpretation is different. Candidate count grows from $13.0$ to $45.6$ as accesses from batch members are merged into one footprint, so the observed set is diluted rather than simply erased. Combining batching with list-level parallelism produces the stronger set degradation reported in Table~\ref{tab:threads}, where recall falls to $0.21$. These serving configurations are therefore useful robustness stress tests, not formal access-pattern defenses.

\section{Unsynchronized Observation and Session Composition}

This appendix supports the free-running experiments in Section~\ref{sec:eval:arrival} and the session-level analysis in Section~\ref{sec:eval:agentic}. The order is deliberate. We first measure whether retrieval activity can be detected without an orchestration channel, then separate semantic decoding from designated-victim attribution, and only afterward evaluate what session structure adds once observations have been associated with one trajectory.

\subsection{Query-Arrival Detection}
\label{app:arrival}

Table~\ref{tab:arrival} reports one $60$\,s free-running capture per background-load configuration, covering approximately $2{,}800$ victim queries per row. The threshold shown for each row is the best operating point for that load.

\begin{table}[t]
\renewcommand{\arraystretch}{1.12}
\caption{Free-running query-arrival detection at the best threshold for each background load.}
\label{tab:arrival}
\centering\scriptsize
\setlength{\tabcolsep}{2.5pt}
\begin{tabular*}{\columnwidth}{@{\extracolsep{\fill}}crcccc@{}}
\toprule
$N$ & hit threshold & detection recall & victim-window precision & delay & false positives/s \\
\midrule
$0$ & $1$ & $\mathbf{0.969}$ & $\mathbf{0.990}$ & $321\,\mu$s & $\ArrivalFpPerSec$ \\
$1$ & $2$ & $0.667$ & $0.090$ & $432\,\mu$s & $311$ \\
$2$ & $2$ & $0.335$ & $0.057$ & $406\,\mu$s & $253$ \\
$4$ & $2$ & $0.171$ & $0.066$ & $569\,\mu$s & $115$ \\
\bottomrule
\end{tabular*}
\par\vspace{2pt}\raggedright\scriptsize
Each row is one $60$\,s capture. Delay is measured from victim-query start. With background traffic, victim-window precision additionally depends on whether an unlabeled event belongs to the designated victim and should not be interpreted as pure event-detection precision.
\end{table}

Without background traffic, arrival detection reaches recall $0.969$ at precision $0.990$. Its median delay is approximately $321\,\mu$s, however, which is longer than the approximately $0.19$\,ms native IVF search measured in our default build. A free-running arrival detector therefore cannot arm the high-resolution temporal probe early enough for the same one-shot retrieval. Spatial observations do not require this retroactive synchronization.

Once concurrent retrieval streams are present, the table mixes two effects: detecting index activity and determining whether that activity belongs to the designated victim. The following experiment separates semantic decoding from this ownership problem.

\subsection{Free-Running Region Recovery}
\label{app:freerun}

We evaluate one shared $4{,}500$-chunk enterprise index with $n_{\text{list}}=128$. Victim and background workers occupy separate cores of the same CCX and issue Poisson-spaced queries with a mean $20$\,ms gap. Each row is one $60$\,s capture over one bit-identical index. The victim's \emph{share} is its fraction of all retrievals.

The \emph{oracle-window} measurement selects polling rounds using the victim's logged execution interval and is used only as a reference. All free-running columns instead use the attacker's own event segmentation with an eight-round window and a two-hit threshold selected on a separate attacker-controlled calibration capture.

The victim uses Faiss \texttt{OnDiskInvertedLists} with the prefetch pool disabled, giving a median single-call latency of approximately $181\,\mu$s on this machine, of which about $126\,\mu$s is the scan itself. This narrower execution window is more difficult for free-running observation than the approximately $650\,\mu$s path produced by the server's 32-thread dispatch. Running the probe changes victim median latency by at most $1.6\,\mu$s over $400$ paired queries, under either a windowed or a free-running probe.

\begin{figure*}[t]
\centering
\includegraphics[width=\textwidth]{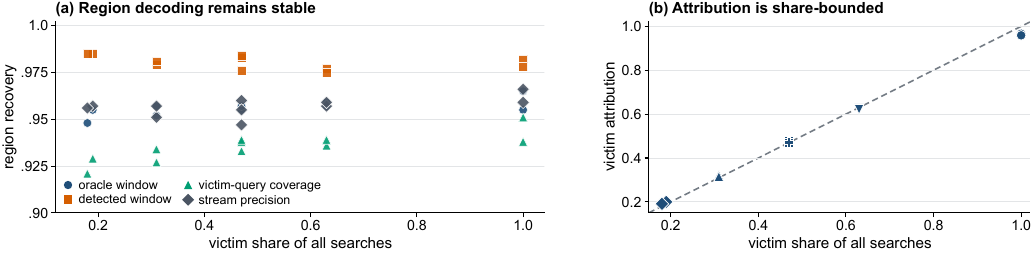}
\caption{Free-running semantic-region recovery without a victim query window. Panel (a) reports oracle-window and attacker-segmented recovery metrics. Panel (b) compares designated-victim recovery with the victim's share of aggregate traffic.}
\label{fig:freerun}
\end{figure*}

\begin{table}[t]
\renewcommand{\arraystretch}{1.10}
\caption{Free-running region-recovery measurements underlying Fig.~\ref{fig:freerun}.}
\label{tab:freerun}
\centering\scriptsize
\setlength{\tabcolsep}{2pt}
\begin{tabular*}{\columnwidth}{@{\extracolsep{\fill}}lccc@{}}
\toprule
background & share & recovery: O/D/Q/S & victim \\
\midrule
none & $1.00$ & $.965/.982/.951/.966$ & $.966$ \\
none & $1.00$ & $.955/.978/.938/.959$ & $.959$ \\
\addlinespace[2pt]
$N=1$ & $.47$ & $.956/.983/.938/.960$ & $.477$ \\
$N=1$ & $.47$ & $.955/.984/.939/.955$ & $.469$ \\
\addlinespace[2pt]
$N=2$ & $.31$ & $.952/.979/.927/.951$ & $.322$ \\
$N=2$ & $.31$ & $.957/.981/.934/.957$ & $.315$ \\
\addlinespace[2pt]
$N=4$ & $.19$ & $.955/.985/.929/.957$ & $.200$ \\
$N=4$ & $.18$ & $.948/.985/.921/.956$ & $.191$ \\
\addlinespace[2pt]
$N=1$, half rate & $.63$ & $.957/.977/.936/.957$ & $.625$ \\
$N=1$, half rate & $.63$ & $.959/.975/.939/.959$ & $.622$ \\
\addlinespace[2pt]
$N=1$, coherent & $.47$ & $.957/.976/.933/.947$ & $.471$ \\
\bottomrule
\end{tabular*}
\par\vspace{2pt}\raggedright\scriptsize
O/D/Q/S = oracle-window / detected-window / victim-query / stream recovery. ``Victim'' additionally requires the event to belong to the designated victim.
\end{table}

The free-running spatial decoder remains accurate at the stream level. Even with four concurrent background workers, victim-query semantic recovery remains approximately $0.92$ to $0.93$, while stream recovery remains approximately $0.96$. By contrast, the designated-victim metric tracks traffic share closely: approximately $0.47$ at share $0.47$, $0.32$ at share $0.31$, and $0.20$ at share $0.19$.

Two controls clarify this distinction. Replacing semantic decoding with either a uniform three-class draw or the calibration prior gives stream accuracy of approximately $0.336$ to $0.352$, while designated-victim correctness tracks approximately $0.34$ times the victim's share. Under this blind event-association procedure, the semantic channel therefore remains useful while ownership information does not exceed the traffic mixture by much.

A single-round detector is also insufficient for this spatial operating point. One $21\,\mu$s sweep over an approximately $180\,\mu$s retrieval captures only about one hit per round. A threshold of two hits reaches detection recall $0.508$, and a threshold of three reaches $0.093$, compared with $0.982$ for the sliding-window segmentation used above. The attacker selects this window using queries it issues itself rather than victim labels.

\subsection{Attribution against Coherent Background Traffic}
\label{app:coherent}

Persistent activity can provide an additional association feature when one workload repeatedly favors the same physical partition. We evaluate this case using a native Faiss victim and co-resident background workers over $P=16$ shared segments. The attacker runs the multi-file set probe continuously without a victim query window.

Each trace is divided into non-overlapping windows of $n$ active probe cycles. At the measured rates of approximately $4.3$k active cycles and $1.7$k victim searches per second, $50$ observations span roughly $20$ victim searches. Results are pooled across eight designated victim partitions per configuration.

We compare two background models. \emph{Scattered} co-residents choose a fresh random partition for every query. \emph{Coherent} co-residents each retain one partition of their own, matching the victim's persistence. The final two configurations reduce the coherent background rate to one half and one quarter of the victim's rate.

\begin{figure*}[t]
\centering
\includegraphics[width=\textwidth]{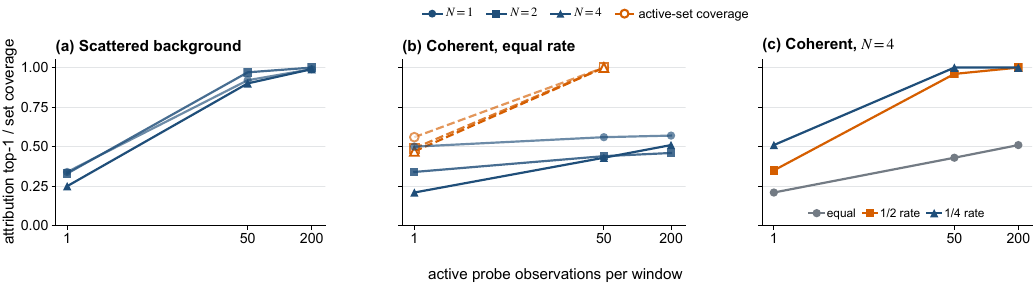}
\caption{Persistent-partition inference under scattered, equal-rate coherent, and reduced-rate coherent background traffic. Filled markers report designated-victim top-1; open markers report recovery of the complete set of active persistent partitions.}
\label{fig:coherent}
\end{figure*}

\begin{table}[t]
\renewcommand{\arraystretch}{1.12}
\caption{Designated-victim and active-set measurements underlying Fig.~\ref{fig:coherent}.}
\label{tab:coherent}
\centering\scriptsize
\setlength{\tabcolsep}{2.5pt}
\begin{tabular*}{\columnwidth}{@{\extracolsep{\fill}}lcccc@{}}
\toprule
background & $N$ & \multicolumn{2}{c}{victim / set} & victim \\
\cmidrule(lr){3-4}\cmidrule(lr){5-5}
& & $1$ obs. & $50$ obs. & $200$ obs. \\
\midrule
scattered & $1$ & $.34/.34$ & $.92/.92$ & $.99$ \\
scattered & $2$ & $.33/.33$ & $.97/.97$ & $1.00$ \\
scattered & $4$ & $.25/.25$ & $.90/.90$ & $.99$ \\
\midrule
coherent & $1$ & $.50/.56$ & $.56/1.00$ & $.57$ \\
coherent & $2$ & $.34/.49$ & $.44/1.00$ & $.46$ \\
coherent & $4$ & $.21/.47$ & $.43/1.00$ & $.51$ \\
\midrule
coherent, $1/2$ rate & $4$ & $.35/.44$ & $.96/1.00$ & $1.00$ \\
coherent, $1/4$ rate & $4$ & $.51/.43$ & $1.00/.97$ & $1.00$ \\
\bottomrule
\end{tabular*}
\par\vspace{2pt}\raggedright\scriptsize
Each slash-separated entry is designated-victim top-1 / top-$(N+1)$ active-set coverage. Windows are non-overlapping. Active-set coverage at $200$ observations was not measured.
\end{table}

Persistence separates the victim from scattered traffic because only one partition accumulates consistently. With equally persistent background sessions, however, the attacker recovers the set of active persistent partitions much more reliably than it identifies which persistent peak belongs to the designated victim. Rate differences restore a distinguishing feature, as shown by the reduced-rate controls. Persistence should therefore be interpreted as a session-association cue when workloads differ, not as general tenant ownership metadata.

\subsection{Agentic Decoder Controls}
\label{app:agentic}

The trajectory experiment of Section~\ref{sec:eval:agentic} assumes that the observations being decoded have already been associated with one session. Every decoder is evaluated offline on the same dumped per-hop Flush+Reload observations from $150$ real six-hop trajectories, so decoder comparisons never cross captures.

Table~\ref{tab:agentic} reports two independent capture sets using the same protocol but different background utilization. Here $m$ is the number of victim retrieval observations available per hop and $N$ is the number of concurrent co-resident streams. The observed trajectories are highly coherent, with self-transition probability $0.86$.

Four controls separate the contribution of sequence structure from prior-only prediction. A uniform transition matrix reduces the Viterbi decoder exactly to the independent decoder. A coherence-only prior, which retains the self-transition rate but discards the index geometry, remains below the full model at every $m$. Ignoring the cache observations altogether yields an exact-match floor of $0.13$, and shuffled observations score below that floor. The gain is therefore attributable to the observations and to the index-derived transition structure together, not to either alone.

\begin{figure*}[t]
\centering
\includegraphics[width=\textwidth]{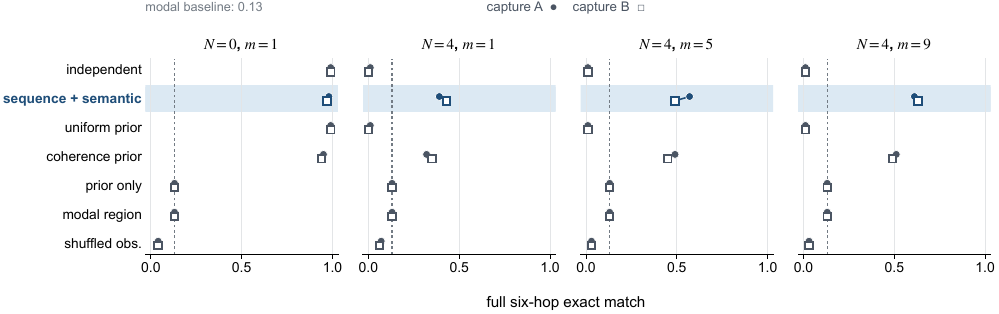}
\caption{Six-hop trajectory recovery for decoder controls in two independent captures. Filled circles denote capture A, open squares denote capture B, and the dotted reference is the modal-region baseline.}
\label{fig:agentic}
\end{figure*}

\begin{table*}[t]
\centering\footnotesize
\setlength{\tabcolsep}{7pt}
\renewcommand{\arraystretch}{1.10}
\caption{Capture-A/capture-B trajectory exact-match accuracy underlying Fig.~\ref{fig:agentic}.}
\label{tab:agentic}
\begin{tabular*}{0.88\textwidth}{@{\extracolsep{\fill}}lcccc@{}}
\toprule
decoder & \shortstack{$N=0$\\$m=1$} & \shortstack{$N=4$\\$m=1$} & \shortstack{$N=4$\\$m=5$} & \shortstack{$N=4$\\$m=9$} \\
\midrule
independent (per-hop argmax) & $\mathbf{.99}$/$\mathbf{.99}$ & $.01$/$.00$ & $.01$/$.01$ & $.01$/$.01$ \\
sequence, semantic prior & $.98$/$.97$ & $\mathbf{.39}$/$\mathbf{.43}$ & $\mathbf{.57}$/$\mathbf{.49}$ & $\mathbf{.61}$/$\mathbf{.63}$ \\
\quad \emph{ctrl:} uniform prior & $.99$/$.99$ & $.01$/$.00$ & $.01$/$.01$ & $.01$/$.01$ \\
\quad \emph{ctrl:} coherence prior & $.95$/$.94$ & $.32$/$.35$ & $.49$/$.45$ & $.51$/$.49$ \\
prior only (constant emission) & $.13$/$.13$ & $.13$/$.13$ & $.13$/$.13$ & $.13$/$.13$ \\
always modal region & $.13$/$.13$ & $.13$/$.13$ & $.13$/$.13$ & $.13$/$.13$ \\
\quad \emph{ctrl:} shuffled observations & $.04$/$.04$ & $.07$/$.06$ & $.03$/$.03$ & $.03$/$.03$ \\
\bottomrule
\end{tabular*}
\end{table*}

The uniform-transition control reproduces the independent decoder, as expected: with a flat transition matrix, Viterbi maximization decomposes into independent per-hop decisions. The improvement of the semantic-prior decoder therefore comes from trajectory transition structure rather than from dynamic programming itself. The coherence-only and prior-only controls further show that sequence structure is useful but does not account for the full result without cache observations.

The same qualitative relationships hold in both independent captures. This supports the interpretation in Section~\ref{sec:eval:agentic}: session structure can amplify noisy semantic observations after session association, but it does not solve the attribution problem measured above.

\section{Generality and Deployment Boundaries}

This appendix examines the prerequisites and transferability of the measured channel. We first isolate physical page and LLC-domain sharing, then evaluate a second serving stack and x86 microarchitecture, and finally characterize analogous leakage in HNSW. These experiments distinguish properties of query-dependent pruning from implementation-specific temporal recoverability.

\subsection{Physical Page and Cache-Domain Sharing}
\label{app:sharing}

We first verify that Flush+Reload depends on shared physical index pages rather than byte-identical contents. A victim repeatedly accesses one cache line of an index-like file while an unprivileged attacker maps a candidate file and probes the same offset. Across $10{,}000$ iterations on the same CCX used for the main experiments, the tested same-inode mappings produce hit fractions between $0.2501$ and $0.2503$. A no-victim control and a byte-identical private copy backed by a different inode produce no detected hits.

The implication is specific to physical sharing. Reusing the same pathname, a hardlink to the same inode, or another reference to that inode preserves the Flush+Reload prerequisite. Unlinking the original pathname after the attacker has already obtained a hardlink does not remove the signal: the retained hardlink continues to expose the same shared pages. This control produces a hit fraction within the $0.2501$ to $0.2503$ range of the other same-inode configurations. Copying the same bytes into an independent file does not. This distinction motivates the threat-model requirement that attacker and victim access the same physical index pages.

\noindent\textbf{Container-level validation.}
We repeat the experiment with the serving stack split across two containers. A Faiss \texttt{IndexIVFFlat} worker using \texttt{OnDiskInvertedLists} serves from a read-only mount in one container, while the free-running set probe executes in another container on a different core of the same CCX. The containers use separate mount, PID, and network namespaces.

Across $60$\,s and approximately $3{,}300$ victim queries per arm, exposing the same inode to both containers yields $2.46$ hits per polling round within victim query windows and $0.0002$ outside them, recovering an average of $4.6$ of the $8$ probed cells. Pointing the attacker at a byte-identical private copy instead produces zero hits across $1{,}763{,}072$ probe rounds. Container separation therefore does not remove the channel when both containers map the same backing pages.

\noindent\textbf{What the container adversary holds.}
The container that mounts the shared index runs with every capability dropped. Its effective, permitted and bounding capability sets are identical and contain no \texttt{CAP\_SYS\_PTRACE}, so the capability cannot be regained from inside. It occupies a separate PID namespace in which the victim is not visible: \texttt{ptrace(PTRACE\_ATTACH)} against the victim's host pid returns \texttt{ESRCH}, and \texttt{/proc/<pid>/mem} returns \texttt{ENOENT}. It nonetheless opens and \texttt{MAP\_SHARED}-maps the mode-$0600$ index, whereas the same container started as an ordinary user is refused with \texttt{EACCES}. Access here follows the file owner's identity rather than privilege, and the uid separation of Section~\ref{sec:defenses} is what removes it.

Two controls show that both conditions are required rather than either alone. Sharing the victim's PID namespace without the capability still fails, and granting \texttt{CAP\_SYS\_PTRACE} without the shared namespace also fails; only both together read victim memory. The kernel's \texttt{ptrace\_scope} setting is therefore not a free variable in this configuration. On the network side the container holds \texttt{CAP\_NET\_RAW} and opens an \texttt{AF\_PACKET} socket, yet captures none of $1{,}973$ marker packets from its own network namespace, against $1{,}973$ of $1{,}976$ when it shares the victim's.

\noindent\textbf{Locating the victim's LLC domain.}
The attacker must also execute in the victim's last-level cache domain. On the AMD EPYC testbed, an attacker that is not told the victim's placement can search the machine by probing one core from each of the $32$ CCXs for $1.5$\,s and selecting the domain with the largest hit count. The sweep identifies the victim's CCX in approximately $48$ to $49$\,s. In one placement, the victim domain produces $537$ hits while every other domain produces zero; with the victim on the other socket, the correct domain produces $460$ hits and the next-highest domain produces one.

This measurement is specific to the tested AMD topology. It shows that hidden initial placement is a search cost rather than an automatic defense when the untrusted workload retains broad CPU affinity.

Restricting the untrusted container to an exclusive cpuset on a different CCX removes the tested cache observation. The kernel rejects placement attempts outside the assigned set, and the attacker's sweep observes zero hits. This result establishes physical LLC-domain separation in our testbed; it should not be interpreted as a measurement of generic cache-way partitioning.

\noindent\textbf{Read-only mappings.}
Faiss opens \texttt{OnDiskInvertedLists} with write access by default. A worker serving from a genuinely read-only mount instead loads the index using \texttt{IO\_FLAG\_READ\_ONLY}, which creates a read-only \texttt{MAP\_SHARED} mapping of the backing inode. Read-only access therefore does not by itself remove Flush+Reload sharing.

We do not measure higher-level Kubernetes volume plumbing. Whether a particular \texttt{ReadOnlyMany} volume, sidecar configuration, or storage plugin exposes the same host inode to mutually untrusted containers is a deployment property outside this experiment.

\subsection{A Milvus Serving Stack}
\label{app:milvus}

We evaluate Milvus as a second serving stack rather than as an independent IVF implementation. Milvus uses Knowhere~\cite{wang2021milvus}, which serializes and serves a Faiss IVF index in this configuration, and ground-truth offsets are derived from the exact serialized index the server uses. Two deployments are reported here and their versions differ: the cell-level measurement below runs on v2.5.3, and the label-level measurement that follows on v2.5.27, the version Table~\ref{tab:livestore} also uses.

\noindent\textbf{Cell recovery on the default corpus.}
We insert the same $5{,}459$-document corpus and issue victim queries through native \texttt{collection.search()} calls over gRPC. The build's ideal rank ceiling is $0.595$ top-1 and $0.860$ top-3, close to the native Faiss configuration. The realized side channels differ substantially, however. Across $300$ trials, the spatial probe narrows $101$ populated cells to an average of $10.9$ candidates at set recall $0.75$. Useful first-touch ordering does not survive the complete serving path: a request takes approximately $400$\,ms including gRPC and server coordination, and the traversal is no longer synchronized with the externally driven microsecond-scale probe. Single-pass top-1 falls to $0.06$, while the two-phase result reaches $0.125$, near the corresponding set-only level.

\noindent\textbf{Semantic region end to end.}
The measurement above scores cells rather than labels. We therefore repeat it on an unmodified \texttt{milvusdb/milvus:v2.5.27} deployment serving the balanced $4{,}500$-chunk enterprise knowledge base of Section~\ref{sec:eval:enterprise}, with the adversary in a second co-located container mapping the same host volume read-only. Knowhere retains $115$ non-empty lists, and the served segment file is mode $0600$ and owned by \texttt{root}.

Over $300$ trials, one victim retrieval read through one probe round recovers the department at $0.969$ $[0.935,0.982]$, and five aggregation rounds give $0.971$. A paired native-Faiss arm replaying the identical query sequence over Milvus' own inverted lists, copied list by list into an \texttt{OnDiskInvertedLists} file, reaches $0.964$. Both arms report the same rank ceiling and agree on the retrieved cell and the department in every trial, so the two serving stacks retrieve the same object. Reading the true probe set instead of the cache trace gives $0.997$.

The serving stack attenuates the spatial channel without reaching the label. Set recall falls from $0.943$ to $0.830$, the observed set grows from $9.7$ to $12.9$ cells, and precision against the true probe set falls from $0.78$ to $0.53$, so roughly half of the cells the querynode's co-resident roles touch are not in the probe set at all. A department is a majority vote over that set, and both the missing and the spurious cells are diffuse with respect to a three-way label. Two controls separate this signal from probe noise: with the victim idle the adversary records no hits in $100$ rounds, and mapping a byte-identical private copy at a different inode while Milvus serves records none either.

This is the most favorable point on the alignment axis. The gap between the true probe set and the cache trace costs about $3\%$ here, against roughly $17\%$ on the single-genre builds of Appendix~\ref{app:align}, because three separately sourced departments are the easiest labels this channel has to read. The result bounds what a served store gives up at this granularity and does not transfer to finer label classes, which we did not ingest into Milvus.

The Milvus experiment therefore supports a narrower generalization than an independent implementation comparison. Query-dependent spatial access survives a heavier serving runtime, while the temporal correspondence visible in native in-process Faiss is substantially attenuated.

\subsection{Intel Raptor Lake}
\label{app:uarch}

We repeat the native-Faiss attack on an Intel Core i9-14900K system with a $36$\,MB shared L3 cache. The knowledge base and IVF construction match the primary experiment, with an ideal rank ceiling of $0.595$ top-1 and $0.860$ top-3.

Spatial set recall remains $1.000$, compared with approximately $0.99$ on the primary AMD Zen~2 system. Temporal recovery transfers less cleanly, reaching approximately $0.30$ top-1 and $0.64$ top-3, or about half of the top-1 rank ceiling rather than roughly three quarters on Zen~2.

The additional candidates are consistent with prefetch behavior on the Intel system. Sequential attacker probing creates severe self-prefetch: a no-victim control reads $104$ of $128$ lines as hits. Randomizing the attacker's probe order removes this artifact, reducing the no-victim result to $0$ of $128$, but the victim's own sequential scans still pull neighboring list heads into the shared cache and increase the measured candidate set from approximately $8.6$ to $15$.

A virtualized experiment on another Raptor Lake system produces top-1 recovery in the same range, and a matched-ceiling synthetic corpus reproduces the qualitative gap. These controls support the conclusion that temporal fidelity is more microarchitecture-sensitive than set membership, without requiring the stronger claim that the channel is microarchitecture invariant.

Two calibrations are required when moving the probe to this second architecture. First, the reload threshold must be derived from the measured cross-core LLC-hit and DRAM distributions. On the Intel system these medians are approximately $150$ and $234$ cycles, substantially closer than the $45$ and $540$ cycle separation on Zen~2. Second, probe order must be randomized to suppress attacker-induced prefetch.

\subsection{HNSW's Coarse Routing Decision}
\label{app:hnswseed}

HNSW does not contain the same intermediate cell hierarchy as IVF. Before the level-0 beam search begins, however, greedy descent from the fixed global entry point terminates at a query-dependent level-0 seed. We separately measure how much information this coarse graph decision contains.

The probe monitors level-1 neighbor records only for the $148$ nodes that possess an upper level. The touched upper-layer set contains approximately the same region information as the final seed, so a set-cadence probe is sufficient and no fine timing is required. Table~\ref{tab:hnswseed} compares a perfect software trace over $1{,}500$ queries with two independent $200$-query cache captures on the padded graph layout.

\begin{table}[t]
\renewcommand{\arraystretch}{1.12}
\centering\scriptsize
\caption{Information in HNSW's level-0 seed and its recovery through the measured cache channel.}
\label{tab:hnswseed}
\setlength{\tabcolsep}{2pt}
\begin{tabular*}{\columnwidth}{@{\extracolsep{\fill}}lrlr@{}}
\toprule
\multicolumn{2}{c}{perfect software trace} & \multicolumn{2}{c}{measured cache channel} \\
\cmidrule(lr){1-2}\cmidrule(lr){3-4}
quantity & value & quantity & value \\
\midrule
level-1 nodes & $148$ & monitored targets & $148$ \\
distinct seeds & $124$ & observed nodes & $4.1$ \\
seed entropy & $6.2$\,b & true descent nodes & $2.9$ \\
nodes touched & $2.98$ & descent recall & $.73$ \\
seed $\to$ region & $.264$ & seed observed & $.82/.99$ \\
set $\to$ region & $.233$ & observed set $\to$ region & $\mathbf{.144/.176}$ \\
seed $\to$ document & $.029$ & perfect-trace ref. & $.219$ \\
seed in answer region & $.303$ & majority / random & $.055/.008$ \\
N/A & N/A & shuffled set / labels & $.040/.030$ \\
\bottomrule
\end{tabular*}
\par\vspace{2pt}\raggedright\scriptsize
The software trace contains $1{,}500$ queries. Cache values are two independent $200$-query captures A/B. Shuffled sets and labels are permutation controls.
\end{table}

The seed is readable but substantially weaker than the expanded graph footprint used for region recovery. Its observed set reaches approximately $0.14$ to $0.18$ region top-1, while the broader adjacency footprint reaches about $0.52$ in the corresponding HNSW experiment. The seed itself predicts a document at only about $0.03$.

This difference follows from HNSW construction. Faiss assigns upper graph levels probabilistically, so the $148$ upper-level nodes form a sparse sample of the corpus rather than a semantic partition. The terminal descent seed lies in the answer's semantic region only about $30\%$ of the time. This structure differs from an IVF coarse quantizer, which clusters the same vector space, and from metadata partitioning, where routing is defined by an explicit application key.

The seed is also nearly unaffected by $\mathit{efSearch}$, with region values $0.261$, $0.267$, and $0.262$ at $\mathit{efSearch}=16$, $32$, and $64$. Greedy upper-level descent completes before the level-0 beam width takes effect.

\subsection{Timed HNSW Adjacency Probing}
\label{app:hnswtimed}

Fine HNSW timing targets a different structure. A node's level-0 adjacency record is accessed when that node is expanded, so first-touch order over adjacency records corresponds to graph expansion order. Flat vector storage does not provide the same temporal signal because vectors are read on every distance computation. In a perfect software trace, modal-position document top-1 from vector visit order is only $0.012$, compared with $0.242$ from expansion order.

Because native Faiss does not expose its graph storage through the same mmap interface used for flat vectors, the timed adjacency experiment uses a Faiss-matching graph traversal over the same graph structure. Set narrowing and order measurement use separate victim executions.

Probing all $5{,}459$ nodes continuously would slow the victim by approximately $170\times$ and alter the traversal being measured. We therefore first recover an unordered candidate set, then time only approximately $31$ surviving nodes. The first pass uses the set cadence, while the second pass polls the survivors at approximately $2\,\mu$s per round against an approximately $48\,\mu$s per-expansion gap. One complete observation consumes $80$ victim executions.

Table~\ref{tab:hnswtimed} compares two layouts at $M=32$ and $\mathit{efSearch}=32$. The \emph{native} layout uses Faiss-style packed adjacency with $256$ bytes per node and approximately $16$ nodes per page. The \emph{padded} layout stores one otherwise identical node record per page to isolate the mechanism.

\begin{table}[t]
\renewcommand{\arraystretch}{1.12}
\centering\scriptsize
\setlength{\tabcolsep}{4pt}
\caption{HNSW document recovery from expansion order under padded and native graph layouts.}
\label{tab:hnswtimed}
\begin{tabular*}{\columnwidth}{@{\extracolsep{\fill}}lcc@{}}
\toprule
metric & padded & native \\
\midrule
observed candidates & $29.8$ & $114.8$ \\
set recall & $.858$ & $.944$ \\
answer in set & $.935$ & $.985$ \\
within-set guess $1/|C|$ & $.034$ & $.009$ \\
document top-1 & $\mathbf{.130}$ & $.008$ \\
document top-5 & $\mathbf{.433}$ & $.049$ \\
region top-1 & $.520$ & $.505$ \\
\bottomrule
\end{tabular*}
\par\vspace{2pt}\raggedright\scriptsize
Both layouts use $200$ queries at $M=32$ and $\mathit{efSearch}=32$. Document predictions use a query-disjoint calibrated position model.
\end{table}

Naive endpoint rules do not explain the padded-layout result. The retrieved document is the last expanded node in none of the measured trials and the first in only $0.015$. A perfect expansion-order trace reaches document top-1 $0.242$ and top-5 $0.690$, so the padded cache probe recovers part of the available temporal information.

The native packed layout preserves the spatial signal while largely eliminating document-level recovery. Its candidate set is larger and set recall is higher, but multiple node records share pages and hardware prefetching merges their observable accesses. Region top-1 remains approximately $0.52$ to $0.51$, while document top-5 falls from $0.433$ to $0.049$. This is the HNSW counterpart of the spatial-temporal asymmetry observed in IVF.

\begin{figure*}[t]
\centering
\includegraphics[width=\textwidth]{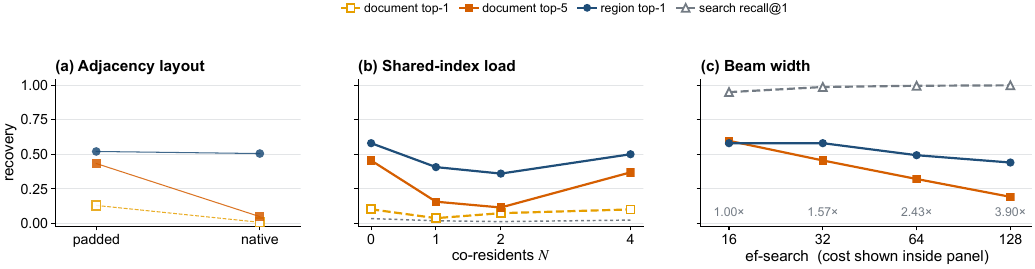}
\caption{HNSW recovery under graph layout, co-resident load, and beam width. Panels (a), (b), and (c) report the layout, load, and $\mathit{efSearch}$ sweeps, respectively.}
\label{fig:hnsw}
\end{figure*}

\subsection{HNSW under Load and Wider Search}
\label{app:hnswsweeps}

Table~\ref{tab:hnswsweeps} evaluates two additional HNSW dimensions on the padded layout. The first varies concurrent HNSW query processes accessing the same adjacency structure at $\mathit{efSearch}=32$. The second varies $\mathit{efSearch}$ without background traffic and reports search cost and recall separately from the cache measurement.

\begin{table}[t]
\renewcommand{\arraystretch}{1.10}
\centering\scriptsize
\caption{HNSW load and beam-width measurements underlying Fig.~\ref{fig:hnsw}b and Fig.~\ref{fig:hnsw}c.}
\label{tab:hnswsweeps}
\textbf{(a) Co-resident load}\\[3pt]
\setlength{\tabcolsep}{3.5pt}
\begin{tabular}{@{}lccccc@{}}
\toprule
$N$ & observed & $1/|C|$ & doc top-1 & doc top-5 & region top-1 \\
\midrule
$0$ & $29.1$ & $0.035$ & $0.102$ & $\mathbf{0.455}$ & $0.580$ \\
$1$ & $71.0$ & $0.019$ & $0.038$ & $0.157$ & $0.407$ \\
$2$ & $119.5$ & $0.013$ & $0.074$ & $0.115$ & $0.360$ \\
$4$ & $68.8$ & $0.024$ & $0.101$ & $0.369$ & $0.500$ \\
\bottomrule
\end{tabular}

\vspace{5pt}
\textbf{(b) Beam width}\\[3pt]
\setlength{\tabcolsep}{2.3pt}
\begin{tabular}{@{}lcccccc@{}}
\toprule
$\mathit{efSearch}$ & observed & $1/|C|$ & doc top-1 & doc top-5 & region top-1 & cost / recall@1 \\
\midrule
$16$ & $15.4$ & $0.066$ & $0.176$ & $\mathbf{0.597}$ & $0.580$ & $1.00\times/0.949$ \\
$32$ & $29.1$ & $0.035$ & $0.102$ & $0.455$ & $0.580$ & $1.57\times/0.986$ \\
$64$ & $56.0$ & $0.018$ & $0.124$ & $0.321$ & $0.493$ & $2.43\times/0.995$ \\
$128$ & $105.1$ & $0.010$ & $0.063$ & $\mathbf{0.192}$ & $0.440$ & $3.90\times/0.998$ \\
exhaustive & N/A & N/A & N/A & N/A & N/A & $13.47\times/1.000$ \\
\bottomrule
\end{tabular}
\par\vspace{2pt}\raggedright\scriptsize
Both sweeps use the padded layout and $150$ trials per row. The load sweep fixes $\mathit{efSearch}=32$. The beam sweep fixes $N=0$ and measures search cost and recall on native Faiss.
\end{table}

The load sweep is not monotonic because $N=4$ oversubscribes the free cores available on the test CCX, slowing the victim and increasing the temporal window available to the probe. The recovery at $N=4$ should therefore not be interpreted as evidence that additional interference improves the underlying channel.

Increasing $\mathit{efSearch}$ enlarges the observed expansion set and reduces practical document recovery, while simultaneously improving retrieval recall@1 from $0.949$ to $0.998$. Region recovery also decreases from $0.58$ to $0.44$. A perfect trace retains substantially more fine-grained information, so this parameter should be interpreted as reducing measured recoverability rather than making traversal oblivious. It is therefore a favorable privacy-quality tradeoff in the evaluated configuration, but not a formal defense.

\section{Defense Measurements}

This appendix provides the exact measurements supporting Section~\ref{sec:defenses}. We first report the privacy-cost curve for increasing query-independent spatial coverage, then summarize the measured mitigation and serving-condition results in one table. The rows use different leakage metrics and should be interpreted within each experiment rather than compared as one common accuracy scale.

\subsection{Leakage and Cost under Query-Independent Coverage}
\label{app:defcurve}

The coverage defense widens the IVF scan beyond the cells selected by the original coarse quantizer. At $n_{\text{list}}=128$ and $n_{\text{probe}}=8$, the \emph{nearest-cells} strategy scans the $m n_{\text{probe}}$ nearest cells, while \emph{fixed-group coverage} augments every selected cell with a predetermined group formed by clustering centroids independently of the query.

Leakage is evaluated using a perfect observer of the resulting accessed set. This removes cache-measurement noise and measures only the semantic information remaining in the defended routing pattern. The department task has random accuracy $0.33$ and majority accuracy $0.37$; the eight-article ECHR task has random accuracy $0.125$ and majority accuracy $0.18$.

Expanding the scan can change the returned nearest neighbor because the system searches more of the index. Across the evaluated partial-coverage configurations, changed results correspond to a better neighbor under the underlying similarity metric rather than a worse one. The defense therefore trades computation for reduced routing dependence without intentionally degrading retrieval quality.

\begin{table*}[t]
\renewcommand{\arraystretch}{1.12}
\caption{Coverage-cost measurements underlying Fig.~\ref{fig:defense}. Leakage is evaluated from the defended access set using an ideal observer.}
\label{tab:defcurve}
\centering\footnotesize
\setlength{\tabcolsep}{6pt}
\begin{tabular*}{0.94\textwidth}{@{\extracolsep{\fill}}lrcccccc@{}}
\toprule
& & \multicolumn{3}{c}{three-source: department} & \multicolumn{3}{c}{legal-8: article} \\
\cmidrule(lr){3-5}\cmidrule(lr){6-8}
coverage strategy & $m$ & cells & cost & top-1 & cells & cost & top-1 \\
\midrule
none & $1$ & $8$ & $1.0\times$ & $0.985$ & $8$ & $1.0\times$ & $0.464$ \\
nearest cells & $2$ & $16$ & $1.9\times$ & $0.982$ & $16$ & $1.8\times$ & $0.434$ \\
nearest cells & $4$ & $32$ & $3.4\times$ & $0.974$ & $32$ & $3.8\times$ & $0.362$ \\
nearest cells & $8$ & $64$ & $6.5\times$ & $0.947$ & $64$ & $7.4\times$ & $0.242$ \\
fixed-group cover & $4$ & $46$ & $4.8\times$ & $0.921$ & $82$ & $8.1\times$ & $0.225$ \\
fixed-group cover & $8$ & $75$ & $7.5\times$ & $0.623$ & $110$ & $12.3\times$ & $0.178$ \\
full coverage & $128$ & $128$ & $12.7\times$ & $\mathbf{0.369}$ & $128$ & $11.9\times$ & $\mathbf{0.169}$ \\
\bottomrule
\end{tabular*}
\end{table*}

Nearest-cell expansion reduces the legal-task signal progressively but leaves the coarse department signal high even after scanning half of all cells, where top-1 remains $0.947$ at $6.5\times$ scan cost. Fixed-group coverage removes more query dependence because each selected cell expands to a query-independent group, but the department task still reaches $0.623$ at approximately $7.5\times$ cost. Full coverage reduces both tasks to their corresponding majority-class levels.

The cost values in Table~\ref{tab:defcurve} are single-threaded microbenchmarks over exactly the scanned cells. The $14\times$ to $69\times$ range reported in Section~\ref{sec:defenses} is measured end to end across the evaluated full-coverage index configurations and is therefore not identical to the $11.9\times$ to $12.7\times$ microbenchmark in this table.

\subsection{Summary of Measured Mitigations}
\label{app:defense}

Table~\ref{tab:defense} separates targeted mitigation, incidental serving effects, prerequisite removal, and attacker-induced overhead. Not every row is a formal defense. Randomized scan order directly targets temporal ordering; coverage targets spatial routing; exclusive CPU placement removes the tested LLC-sharing prerequisite; batching, parallelism, and wider HNSW search instead reduce measured recoverability as side effects of serving configuration.

Victim-side performance monitoring is a weak detector of this attack. High-frequency probing reduces persistent victim throughput by $0.6\%$, from $1{,}743$ to $1{,}732$ searches per second across paired runs, within the approximately $\pm5\%$ run-to-run variation we observe. The probe itself is more distinctive, executing \texttt{clflush} and high-frequency reload timing continuously, so host-side monitoring of co-resident activity is the more promising detection point.

\begin{table*}[t]
\renewcommand{\arraystretch}{1.12}
\centering\footnotesize
\setlength{\tabcolsep}{3pt}
\caption{Measured mitigation and serving-condition effects, separated by target, leakage effect, retrieval effect, and system cost.}
\label{tab:defense}
\begin{tabular*}{\textwidth}{@{\extracolsep{\fill}}p{2.7cm}p{2.1cm}p{5.1cm}p{2.6cm}p{3.2cm}@{}}
\toprule
mechanism & targeted granularity & measured leakage effect & retrieval effect & system cost / condition \\
\midrule
random scan order & order / exact cell & calibrated recovery $0.437\to0.147$, close to its set-only level $0.153$; naive earliest-hit falls to $0.087$ & returned top-$k$ unchanged & $+2.5\%$ execution time \\
batch $16$ & primarily temporal order & order $0.225\to0.072$; set recall $0.998\to0.703$ while candidate count grows $13.0\to45.6$ & unchanged serving algorithm & $2.71\times$ throughput; higher per-call latency \\
batch + list parallelism & spatial and temporal & set recall $1.00\to0.21$; exact-cell top-1 $0.426\to0.009$ in paired configuration & unchanged serving algorithm & incremental cost not isolated \\
partial coverage, $m=8$ & set / region & department $0.985\to0.947$ & can improve nearest-neighbor result by searching more cells & $6.5\times$ scanned-set microbenchmark \\
full coverage & set / region & department $0.985\to0.369$, near majority $0.37$ & exhaustive search over indexed vectors & $12.7\times$ scanned-set microbenchmark; $14\times$ to $69\times$ end-to-end latency \\
$\mathit{efSearch}=128$ & HNSW document / region & document top-5 $0.597\to0.192$; region $0.58\to0.44$ & recall@1 $0.949\to0.998$ & $3.9\times$ execution time \\
exclusive cpuset & LLC-domain prerequisite & attacker cannot enter victim CCX; tested cache sweep observes no hits & no search-algorithm change & dedicates CPU placement across trust domains \\
index churn & calibrated map & append: department $0.987$ unchanged; quantizer retrain: $0.987\to0.383$, restored to $0.971$--$0.976$ by $30$ labeled queries & unchanged serving algorithm & not a mitigation; resynchronization cost only \\
attacker probe load & measurement overhead & not a mitigation & no retrieval change intended & approximately $0.6\%$ victim-throughput reduction \\
\bottomrule
\end{tabular*}
\par\vspace{2pt}\raggedright\scriptsize
Before/after values should be compared only within one row because configurations and leakage metrics differ. ``Incremental cost not isolated'' means that the additional cost of list parallelism and batching was not measured independently. The final row reports attack-induced victim overhead and is included only to support the detection discussion.
\end{table*}

Randomized scan order is the clearest targeted mitigation in this table. It leaves the selected IVF cells and returned result unchanged while reducing exact-cell recovery to approximately the level available from the unordered set alone. Its low cost follows from the fact that IVFFlat correctness does not depend on the order in which selected lists are scanned.

Spatial coverage exhibits the opposite tradeoff. Partial coverage leaves substantial semantic information in the accessed set, while full query-independent coverage reaches the class prior only after most or all of the pruning benefit is removed. This distinction is why Section~\ref{sec:defenses} treats temporal and spatial leakage separately.

The remaining rows should not be interpreted as formal privacy guarantees. Batching and parallel execution disrupt measurement through interleaving; increasing $\mathit{efSearch}$ broadens HNSW traversal and reduces practical recoverability; exclusive cpuset allocation prevents the tested shared-LLC observation by separating trust domains. None of these results establishes generic access-pattern obliviousness outside the measured configuration.

\noindent\textbf{Victim-side detection cost.}
The attack itself reduces persistent-victim throughput from approximately $1{,}743$ to $1{,}732$ searches per second across five paired $3$\,s measurements, a change of about $0.6\%$. This is smaller than the approximately $\pm5\%$ run-to-run spread measured on the same system. Victim slowdown alone is therefore a weak signal in our testbed. The attacker's repeated \texttt{clflush} and reload behavior may offer a more direct host-side detection target, but we do not evaluate such a detector.

\end{document}